\documentclass[12pt]{article}

\usepackage[utf8]{inputenc}
\usepackage{amsmath,graphicx}
\usepackage[authoryear,round]{natbib}
\newcommand{\cbl}{\color{black}}
\usepackage{hyperref}
\usepackage{doi}  % Format DOIs cleanly and hyperlink them
\usepackage{booktabs}
\usepackage{makecell}
\usepackage{fullpage}
\usepackage{lineno}
\usepackage{xcolor}
\usepackage{pdflscape}
\usepackage{hyperref}
\usepackage{authblk}
\usepackage{amssymb}
\usepackage{algorithm}
\usepackage{algpseudocode}
\usepackage{upgreek} %For upright Greek letters.
\title{Information Imbalance Characterises the Sensitivity of Parameter Space Directions from Analysis of Model Sloppiness}

\author[1]{Yihan Liu}
\author[1,3,4]{Matthew P. Adams}
\author[5,6]{Antonietta Mira}
\author[1,2,3]{Christopher Drovandi}
\affil[1]{School of Mathematical Sciences, Queensland University of Technology (QUT), Brisbane, Australia.}
\affil[2]{ARC Centre of Excellence for the Mathematical Analysis of Cellular Systems (MACSYS), Australia}
\affil[3]{Centre for Data Science, Queensland University of Technology (QUT), Brisbane, Australia}
\affil[4]{Securing Antarctica’s Environmental Future, Queensland University of Technology (QUT), Brisbane, Australia}
\affil[5]{Faculty of Economics, Università della Svizzera Italiana, Lugano, Switzerland}
\affil[6]{Department of Science and High Technology, Insubria University, Varese, Italy}
\date{}

\begin{document}

%\linenumbers

\maketitle

\begin{abstract}
Parameter identifiability and sensitivity analysis help establish how well model parameters can be constrained by data and how changes in their values affect model outputs. These outputs may depend on combinations of parameters rather than on each parameter separately. The analysis of model sloppiness identifies directions in parameter space and orders them by sensitivity. Each direction represents a combination of parameter changes, but the analysis does not directly determine how many directions are needed to describe variation in model outputs. {\cbl In this work, we propose combining the analysis of model sloppiness with information imbalance to assess nested sets of parameter-space directions in relation to model outputs across posterior samples. These sets are formed by progressively including directions from most sensitive to least sensitive.} Information imbalance measures whether samples that are close in the selected parameter representation also produce similar outputs. We evaluate the proposed method using seven models, with three representative models presented in the main document and four additional models in the supplementary material. Across these examples, the method identifies combinations of parameter-space directions that help explain variation in model outputs.
{\cbl The results demonstrate that the selected set of directions can change between observation and forecasting intervals.} Open-access software to replicate all results is available on \href{https://github.com/YiH-Liu/sloppiness-information-imbalance.git}{GitHub}~\cite{Liugit}.
\end{abstract}

\maketitle

%\tableofcontents
\newpage
\section{Introduction} \label{sec:Intro}
Mechanistic mathematical models use parameters to represent properties of a system, such as rates of movement or growth. Changes in these parameters can alter model outputs, such as predicted population sizes or concentrations over time~\citep{murray2002mathematical}. Understanding how parameter values affect model outputs helps explain which values are consistent with observed data and how uncertainty in those values affects predictions~\citep{transtrum2010nonlinear,liu2024likelihood,liu2025parameter}. Previous studies have examined how variation associated with individual parameters affects model outputs, helping to relate differences in predictions to particular parameters~\citep{byun2020mathematical,linderman2010characterizing,johnson2021lymph,segovia2004identifying,liu2025parameter}. However, model outputs may depend on combinations of parameters rather than on individual parameters separately~\citep{waterfall2006sloppy,gutenkunst2007universally,transtrum2011geometry}. For example, if an output depends on the sum of two parameters, increasing one parameter while decreasing the other by the same amount leaves the output unchanged. This motivates identifying which parameter combinations are important for explaining variation in model outputs and examining whether these same combinations remain important when making predictions under new conditions.

The challenge of identifying relevant parameter combinations has been extensively investigated through the analysis of model sloppiness~\citep{vollert2023strategic,brown2003statistical,transtrum2015perspective,monsalve2022analysis}. The analysis of model sloppiness is a form of sensitivity analysis that characterises how changes in parameter values affect the model--data fit. {\cbl It constructs an orthogonal basis for the parameter space.} The number of basis directions equals the number of model parameters. Each direction specifies a combination of changes in the model parameters. These directions are ordered from stiff to sloppy, corresponding to higher and lower sensitivities, respectively. Changes along stiff directions have a large effect on the model--data fit, whereas changes along sloppy directions have little effect. Although the analysis of model sloppiness identifies a complete set of directions, variation in particular model outputs may be governed primarily by only a small subset. Changes along the remaining directions may have comparatively little influence on those outputs. In this work, we refer to directions that play a dominant role in determining variation in the model outputs of interest as important directions. The key challenge is to establish which combinations of the identified directions are needed to describe this variation.

The analysis of model sloppiness orders directions by sensitivity but does not explicitly indicate which directions are needed to describe variation in particular model outputs. One strategy is to choose a cut-off in the ordering from stiff to sloppy and assume that all directions beyond this cut-off have a negligible influence on the model outputs of interest~\citep{vollert2023strategic}. This approach has been successfully applied to reduce a coral calcification model~\citep{vollert2023strategic}. \citet{vollert2023strategic} observed that parameters associated with particular mechanisms predominantly appeared in the sloppy directions. They reduced the model by relaxing the corresponding mechanisms. The reduced model reproduced the outputs of the original model under the conditions considered. However, it remained unclear whether the model could be reduced further while preserving those outputs. The approach did not provide a systematic criterion for determining whether any additional parameter-space directions could be omitted.

This example highlights the need to determine which directions identified by the analysis of model sloppiness are important for describing variation in specified model outputs. Information imbalance, introduced by \citet{glielmo2022ranking}, provides a way to assess the directions identified by the analysis of model sloppiness through their relationship with model outputs. In general, information imbalance measures whether samples that are close together in one representation are also close together in another. Previous studies have used it to compare the information retained by different representations of the same system~\citep{darby2022compressing,donkor2024beyond}. It has also been used to identify variables or combinations of variables that help describe a target quantity~\citep{diPino2025interfacialCatalysis,wild2025dii}, and to infer causal relationships in high-dimensional dynamical systems~\citep{delTatto2024robust}. The same principle can be applied to parameter-space directions. Projecting parameter samples onto selected directions gives an alternative representation of those samples. Information imbalance can then assess whether samples that are close in this representation also produce similar model outputs. This comparison provides a way to assess selected directions together in relation to the outputs of interest. To our knowledge, information imbalance has not previously been used to assess combinations of directions identified by the analysis of model sloppiness. We investigate this application under both observation and forecasting conditions.

In this work, we present a new method that combines the analysis of model sloppiness and information imbalance to characterise which parameter-space directions are important for describing variation in model outputs. We examine their importance over both observation and forecasting intervals. The analysis of model sloppiness identifies directions in parameter space and orders them from stiff to sloppy. The parameter samples used to evaluate information imbalance are drawn from the posterior distribution obtained through Bayesian inference~\citep{gelman2013bayesian}. Each sample is projected onto the identified directions to obtain the values of the corresponding parameter combinations. For each posterior sample, the model output is evaluated using the parameter values in that sample. This gives paired samples of the parameter combinations and model outputs for the information imbalance analysis. We begin with the stiffest direction and evaluate information imbalance between the posterior samples projected onto this direction and their corresponding model outputs. We then add directions one at a time, from stiff to sloppy. At each step, information imbalance is recomputed using the projections onto all included directions and the same model outputs. Lower information imbalance indicates that posterior samples with similar projected parameter values tend to produce similar model outputs. A decrease when an additional direction is included therefore suggests that this direction improves the correspondence between the projected samples and their outputs. An increase suggests that adding the direction weakens this correspondence. {\cbl The minimum information imbalance identifies the selected set of directions among the nested sets considered for the outputs of interest.} In this study, the outputs of interest comprise model outputs over both the observation and forecasting intervals.

We validate the proposed method using six simple models and one coral calcification model considered in both its full and reduced forms~\citep{galli2018atp,vollert2023strategic}. The six simple models consist of three non-sloppy models, in which all parameter-space directions are required to describe variation in the model outputs, and three sloppy models, in which only a subset of the directions is required. To keep the main document concise, one representative non-sloppy model and one representative sloppy model are presented in the main document, while the remaining four simple models are included in the supplementary material for further validation. For the sloppy models, the relevant directions are known in advance, allowing us to directly assess whether the proposed method identifies them correctly. Across all six simple models, the method successfully characterises the parameter-space directions known to be important for describing variation in the model outputs. {\cbl For the two representative models presented in the main document, we further demonstrate how the neighbourhood correspondence between parameter representations and simulated outputs changes across observation and forecasting intervals.} We then apply the method to a more complex 20-parameter coral calcification model~\citep{galli2018atp} and its 12-parameter reduced counterpart~\citep{vollert2023strategic}, demonstrating its ability to characterise parameter combinations that are important for describing variation in the model outputs when the underlying parameter relationships are less apparent.

\section{Methods}\label{sec:Methods}
\subsection{ Model Calibration }\label{sec: Model Calibration}
In Bayesian statistics, inferences about the model parameter $\theta \in \Theta$ are derived from the posterior distribution. Initial beliefs about the parameters are expressed through the prior distribution $\pi(\theta)$, which is then updated by observing data $y_{\text{obs}} \in \mathcal{Y}$ through the likelihood function $\text{p}(y_{\text{obs}}|\theta)$ of the model. By Bayes' theorem, the posterior can be written as:
\begin{equation*}
    \pi(\theta \mid y_{\text{obs}})
    =
    \frac{\mathrm{p}(y_{\text{obs}} \mid \theta)\pi(\theta)}
    {\int_{\Theta} \mathrm{p}(y_{\text{obs}} \mid \theta)\pi(\theta)\,\mathrm{d}\theta}.
\end{equation*}
Numerous algorithms can sample from a target posterior distribution, such as Markov chain Monte Carlo (MCMC), Hamiltonian Monte Carlo (HMC) and sequential Monte Carlo (SMC)~\citep{andrieu2003introduction,girolami2011riemann,delmoral2006sequential}. In this work, SMC~\citep{delmoral2006sequential,chopin2002sequential,south2019sequential} is used to generate posterior samples for the six simple models. SMC constructs a sequence of intermediate distributions that gradually transition from the prior distribution to the posterior distribution. A key advantage of SMC in the present study is that it requires relatively little manual tuning of proposal parameters, making it convenient for applying the same inference framework across multiple models with different posterior structures. Further implementation details and settings are provided in the supplementary material. Sampling from the posterior distribution using the SMC algorithm~\citep{delmoral2006sequential,chopin2002sequential,south2019sequential} requires repeated evaluation of the likelihood function. Of the six simple models considered in this work, one is a multivariate autoregressive model of order one, MAR(1), presented in the supplementary material, for which the likelihood is evaluated using a Kalman filter~\citep{shumway1982approach}. For the remaining five deterministic models, the observed data, $y_{\mathrm{obs}}$, are generated by adding Gaussian noise to the model output, $y_{\mathrm{model}}(\theta,t_k)$:
\begin{equation*}
y_{\mathrm{obs},k}=y_{\mathrm{model}}(\theta,t_k)+\epsilon_k, \qquad
\epsilon_k \sim \mathcal{N}(0,\sigma^2),\qquad
k=1,2,\ldots,K.
\end{equation*}
Equivalently,
\begin{equation*}
y_{\mathrm{obs},k}\mid\theta \sim \mathcal{N}\!\left(y_{\mathrm{model}}(\theta,t_k), \sigma^2 \right).
\end{equation*}
Assuming that the observation errors are independent, the log-likelihood is
\begin{equation*}
\label{eq:log_gaussian}
\ell(\theta\mid y_{\mathrm{obs}}) =\sum_{k=1}^{K}\log\left[\phi\!\left(y_{\mathrm{obs},k}\mid y_{\mathrm{model}}(\theta,t_k),\sigma^2\right)\right],
\end{equation*}
where $\phi(x\mid\mu,\sigma^2)$ denotes the Gaussian probability density function with mean $\mu$ and variance $\sigma^2$, and $\theta$ denotes the model parameters.

\subsection{Analysis of Model Sloppiness}\label{sec:Analysis of Model Sloppiness}
In our method, the analysis of model sloppiness is used to identify and order directions in parameter space according to their sensitivity to the model--data fit, from the stiffest to the sloppiest. Stiff directions correspond to parameter combinations for which small perturbations can produce relatively large changes in the model--data fit, whereas sloppy directions correspond to combinations for which perturbations have comparatively little effect. A model is referred to as sloppy when the sensitivities associated with different parameter-space directions span a wide range, such that changes along stiff directions have a substantially greater effect on the model--data fit than changes along sloppy directions~\citep{waterfall2006sloppy,gutenkunst2007universally}.

These directions are obtained through the eigendecomposition of a sensitivity matrix~\citep{gutenkunst2007universally}. The sensitivity matrix, $S$, is a symmetric square matrix of dimension $N_p \times N_p$, where $N_p$ is the number of model parameters included in the analysis. Parameters associated with measurement error are excluded, as they may yield parameter-space directions that are trivial or difficult to interpret~\citep{monsalve2022analysis}. The eigendecomposition of the sensitivity matrix, $S$, yields a set of eigenvalues, $\{\lambda_i\}_{i=1}^{N_p}$, and corresponding eigenvectors, $\{v_i\}_{i=1}^{N_p}$. {\cbl Each eigenvector, $v_i\in\mathbb{R}^{N_p}$, defines a direction in the parameter space. For computation, the eigenvector matrix is divided by its Frobenius norm. This applies the same scaling factor to all eigenvectors, preserving their orthogonality and the ordering of distances in the eigenparameter spaces. Consequently, this common scaling does not affect the information imbalance. For display in the sloppiness tables, each eigenvector is further divided by its largest absolute entry, and its sign is adjusted so that a largest-magnitude entry is positive. These display adjustments are not used in the projections or information-imbalance calculations.}

These directions are ordered from stiff to sloppy according to the magnitudes of their corresponding eigenvalues. We order the eigenvalues such that $\lambda_1 \geq \lambda_2 \geq \cdots \geq \lambda_{N_p}$ and scale each eigenvalue by the largest eigenvalue, $\lambda_1$, to indicate the relative sensitivity associated with each direction. The resulting normalised eigenvalues satisfy $0 \leq \lambda_i/\lambda_1 \leq 1$ for $i=1,2,\ldots, N_p$. Directions associated with large eigenvalues are referred to as stiff directions. In contrast, directions associated with small eigenvalues are referred to as sloppy directions.

The sensitivity matrix can be constructed in different ways, depending on how sensitivity to the model--data fit is quantified. For example, \citet{monsalve2022analysis} discuss approaches based on the Hessian of the cost function, its Levenberg--Marquardt approximation, and Bayesian formulations derived from the posterior distribution. In this work, we use the posterior covariance method, in which the sensitivity matrix is defined as the inverse of the covariance matrix of the posterior distribution, or of an empirical approximation to this covariance matrix. The analysis of model sloppiness is summarised in Algorithm~\ref{alg:sloppiness} and results in $N_p$ normalised directions in parameter space and their corresponding normalised eigenvalues, denoted by $\{v_i,\lambda_i/\lambda_1\}_{i=1}^{N_p}$.
\begin{algorithm}[H]
\caption{Analysis of Model Sloppiness}
\label{alg:sloppiness}
\begin{algorithmic}[1]
\State Perform model calibration to obtain estimates of parameter $\Theta$
\State Compute the sensitivity matrix $S=\Sigma^{-1}$
\State Perform eigendecomposition of $S$, $Sv_{i} = \lambda_{i}v_{i}, \quad i=1,\ldots,N_p$
\State Sort and normalise $\lambda_i$ in descending order, $\lambda_1/\lambda_1 \geq \lambda_2/\lambda_1 \geq \cdots \geq \lambda_{N_p}/\lambda_1$
\State {\cbl Reorder the eigenvectors according to the descending eigenvalues}
\State {\cbl Return the eigenvector matrix divided by its Frobenius norm, together with the corresponding eigenvalues}
\end{algorithmic}
\end{algorithm}

\subsection{Information Imbalance} \label{sec:Information Imbalance}

Information imbalance is used to assess how informative the parameter combinations derived from analysing model sloppiness are about the corresponding model outputs. Information imbalance uses the quantity $\Delta(X \to Y)$ to quantify the extent to which neighbourhood structure in space $X$ is preserved in space $Y$. Given a set of paired samples $\{(X_i,Y_i)\}_{i=1}^N$, it evaluates whether samples $X_j$ that are close to $X_i$ in $X$-space have corresponding samples $Y_j$ that remain close to $Y_i$ in $Y$-space. A low value of $\Delta(X \to Y)$ indicates that the local neighbourhood structure of $X$ is well preserved in $Y$, whereas a high value indicates that points that are close in $X$ do not generally remain close in $Y$. When $X$ denotes the eigenparameter space and $Y$ the corresponding model-output space, information imbalance quantifies how well the selected eigenparameters preserve the neighbourhood relationships of the resulting model outputs.

Consider $N$ paired samples represented in two spaces,
$\{(X_i,Y_i)\}_{i=1}^{N}$, where $X_i\in X$ and $Y_i\in Y$ denote the 
representations of the $i$th sample in $X$-space and $Y$-space, 
respectively. To evaluate the information imbalance $\Delta(X\to Y)$, 
we first define the pairwise distances within the two spaces as
\begin{equation*}
d_X(i,j), \quad d_Y(i,j),
\end{equation*}
for all pairs $i,j \in \{1,2,\dots,N\}$ such that $i \neq j$. Throughout this work, pairwise distances are computed using the Euclidean metric. For each sample $X_i$, we identify its nearest neighbour $X_{j^*(i)}$, defined by
\begin{equation}
\label{eq:jstar}
j^*(i) = \arg\min_{j \neq i} d_X(i,j).
\end{equation} 

\begin{figure}[htp!]
\centering
\includegraphics[width=0.9\textwidth]{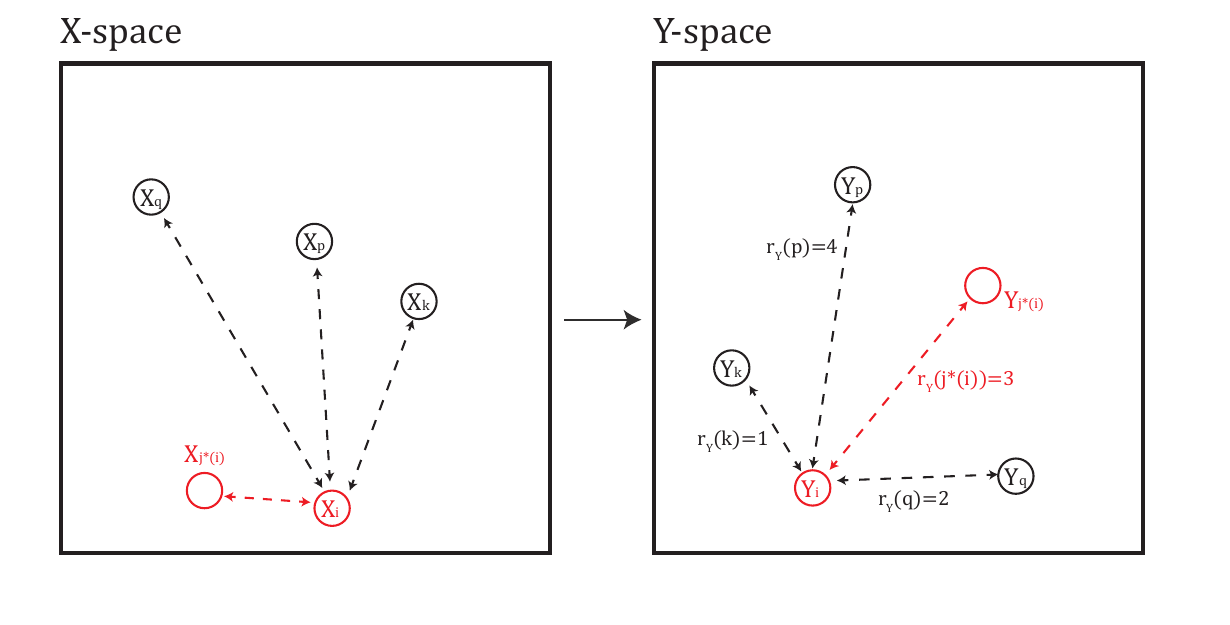}
\caption{Schematic illustration of the information imbalance $\Delta(X \to Y)$. For a given pair of corresponding sample, $X_i$ and $Y_i$, the nearest neighbour of $X_i$, denoted by $X_{j^*(i)}$, is identified using the distance $d_X$. The distances from the corresponding point $Y_i$ to all other points in the $Y$ space are then computed and ordered. The quantity $r_Y(j^*(i))$ denotes the order of $Y_{j^*(i)}$ among these distances. In this example, the point in the $Y$ space corresponding to $X_{j^*(i)}$ is the third-nearest neighbour of $Y_i$, giving $r_Y(j^*(i))=3$.}
\label{Fig:info}
\end{figure}

We then define $r_Y(j^*(i))$ as the position of $Y_{j^*(i)}$ in the ordered list of distances $\{d_Y(i,j)\}_{j \neq i}$. Specifically, we compute the distances $d_Y(i,j)$ for all $j \neq i$, sort them in ascending order, and let $r_Y(j^*(i))$ be the index of $d_Y(i,j^*(i))$ in this ordered list (with index $1$ corresponding to the smallest distance). Equivalently, $r_Y(j^*(i))$ can be written as
\begin{equation}
\label{eq:ry}
   r_Y(j^*(i))=1 +\sum_{j \neq i}\mathbf{1}\left(d_Y(i,j)<d_Y(i,j^*(i))\right), 
\end{equation}
where $\mathbf{1}(\cdot)$ denotes the indicator function. A graphical illustration of how to compute $r_Y(j^*(i))$ is shown in Figure~\ref{Fig:info}

Once all values $r_Y(j^*(i))$ for $i = 1,2,\dots,N$ have been computed, the information imbalance from $X$ to $Y$ is defined as
\begin{equation}
\label{eq:delta}
\Delta(X \to Y)= \frac{2}{N^2} \sum_{i=1}^N r_Y(j^*(i)).  
\end{equation}
{\cbl Since $1 \leq r_Y(j^*(i)) \leq N-1$, the information imbalance satisfies
\[
\frac{2}{N}
\leq
\Delta(X \to Y)
\leq
\frac{2(N-1)}{N}.
\]
The lower bound is attained when the nearest neighbour of every sample in $X$ remains its nearest neighbour in $Y$, and approaches zero as $N$ increases. Under random pairing and assuming no tied distances, the output-space neighbour position is uniformly distributed over $\{1,\ldots,N-1\}$, giving
\[
\mathbb{E}[r_Y(j^*(i))]=\frac{N}{2},
\qquad
\mathbb{E}[\Delta(X \to Y)]=1.
\]
Thus, values close to the lower bound indicate strong preservation of local neighbourhood structure, while $1$ provides the random-pairing reference. Values greater than $1$ indicate that the neighbours selected in $X$ have larger average output-space positions than this reference. The computation of information imbalance is summarised in Algorithm~\ref{alg:information_imbalance}.}
\begin{algorithm}[H]
\caption{Computation of information imbalance}
\label{alg:information_imbalance}
\begin{algorithmic}[1]
\State Consider paired samples $\{(X_i,Y_i)\}_{i=1}^{N}$
\State Compute pairwise Euclidean distances $d_X(i,j)$ and $d_Y(i,j)$ for all $i\neq j$
\For{$i=1,\ldots,N$}
\State Identify the nearest neighbour of $X_i$, $j^*(i)$, using Eq.~\eqref{eq:jstar}
\State Compute the order of $Y_{j^*(i)}$ in $Y$-space, $r_Y(j^*(i))$, using Eq.~\eqref{eq:ry}
\EndFor
\State Compute the information imbalance,
$\Delta(X\to Y)$, using Eq.~\eqref{eq:delta}
\State Return $\Delta(X\to Y)$
\end{algorithmic}
\end{algorithm}

\subsection{Eigenparameter-Based Information Imbalance Analysis} \label{sec:Eigenparameter-Based Information Imbalance Analysis}
In Sections~\ref{sec:Analysis of Model Sloppiness} and \ref{sec:Information Imbalance}, we introduced the analysis of model sloppiness and the computation of information imbalance between two spaces, respectively. Here, we combine these approaches into a new method for characterising the parameter-space directions that are important for describing variation in model outputs both within the observed data range and under extrapolation beyond it.

Consider a mathematical model given by
\begin{equation*}
y_{\text{obs}} = y_{\text{model}}(\theta) + \epsilon,
\end{equation*}
where $\theta \in \mathbb{R}^{N_p}$ denotes the parameter vector, $y_{\text{model}}(\theta)$ denotes the underlying deterministic noise-free model, and $y_{\text{obs}}$ denotes the observed data generated by adding noise $\epsilon$ to the deterministic noise-free model.

First, one needs to choose an appropriate parameterisation of the model parameters $\theta$. For example, if the parameters are positive and have substantially different scales, it may be appropriate to work with their logarithms. The analysis of model sloppiness is then performed using the chosen parameterisation.

As described in Section~\ref{sec:Analysis of Model Sloppiness}, the analysis of model sloppiness identifies directions in parameter space and orders them from stiffest to sloppiest. Each direction defines an eigenparameter representing a linear combination of the parameters in the chosen parameterisation.

To evaluate information imbalance, we require parameter samples and their corresponding model outputs. In this work, we draw $M$ samples from the posterior distribution using SMC, denoted by $\Theta = \{\theta^{\left(m\right)}\}_{m=1}^{M}$. The prior distribution is specified according to the chosen parameterisation. Each posterior sample is projected onto the identified directions to obtain the corresponding eigenparameter values. For the $m$th posterior sample, the value of the $i$th eigenparameter is
\begin{equation*}
\label{eq:eigenparameter}
\hat{\theta}_i^{(m)}
=
\sum_{j=1}^{N_p}
\theta_j^{(m)}v_{ij},
\end{equation*}
where $\hat{\theta}_i^{(m)}\in\mathbb{R}$, $\theta_j^{(m)}$ is the $j$th parameter in the $m$th posterior sample, and $v_{ij}$ is the $j$th element of the $i$th eigenvector. The values of the $i$th eigenparameter across all $M$ posterior samples are collected in the vector
\begin{equation*}
\hat{\theta}_i
=
\left[
\hat{\theta}_i^{(1)},
\hat{\theta}_i^{(2)},
\ldots,
\hat{\theta}_i^{(M)}
\right]^\top
\in\mathbb{R}^{M}.
\end{equation*}
This gives the set of eigenparameter sample vectors $\{\hat{\theta}_i\}_{i=1}^{N_p}$.

For each posterior sample, the corresponding deterministic model output is computed using the parameter values in that sample,
\begin{equation*}
y_m
=
y_{\text{model}}\!\left(\theta^{\left(m\right)},t\right),
\qquad
m=1,\ldots,M,
\end{equation*}
where $t$ denotes the evaluation times within the selected target interval. This interval may correspond to the observed data range or an forecasting interval. The model-output space is constructed as
\begin{equation*}
Y
=
\left\{
y_m
\right\}_{m=1}^{M}.
\end{equation*}
Each point in $Y$ therefore corresponds to one posterior parameter sample. 

We construct the eigenparameter space progressively, beginning with the stiffest direction. Additional directions are included one at a time, following their order from stiffest to sloppiest. When the first $i$ directions are included, the eigenparameter space is
\begin{equation*}
X
=
\hat{\theta}^{\left(i\right)}
=
\left\{
\left[
\hat{\theta}_1^{(m)},
\ldots,
\hat{\theta}_i^{(m)}
\right]^\top
\right\}_{m=1}^{M},
\qquad
i=1,\ldots,N_p.
\end{equation*}
Thus, $X$ contains $M$ points. The $m$th point in $X$ is paired with $y_m$ in $Y$, as both are derived from the same posterior sample, $\theta^{\left(m\right)}$. For each $i$, we compute the information imbalance from $X$ to $Y$ using Algorithm~\ref{alg:information_imbalance}. The model-output space remains unchanged as additional eigenparameters are included. {\cbl For comparison, we also compute information imbalance using the full parameter vector, without projecting the posterior samples onto the identified directions. The corresponding model outputs remain the same. They provide a reference for assessing whether using a selected set of eigenparameters improves the correspondence between neighbours in parameter space and neighbours in model-output space.}

If the selected eigenparameters are informative about the model outputs, samples that are close in the eigenparameter space should also produce similar outputs. Lower information imbalance indicates stronger preservation of this local neighbourhood structure. A decrease when an additional eigenparameter is included therefore indicates improved neighbourhood correspondence with the model-output space. An increase indicates that this correspondence has weakened. {\cbl We select the nested set with the lowest information imbalance and denote the number of directions in this set by $k$,}
\begin{equation*}
k
=
\operatorname*{arg\,min}_{i\in\{1,\ldots,N_p\}}
\Delta\!\left(\hat{\theta}^{\left(i\right)}\rightarrow Y\right).
\end{equation*}
{\cbl The selected set contains the first $k$ directions in the ordering from stiffest to sloppiest. We compare these nested sets to determine where to place a cut-off in the stiffness ordering for the selected model outputs. The ordering obtained from the posterior distribution calibrated to the observed data provides a systematic basis for constructing the candidate sets. Progressively including sloppier directions then allows us to assess whether extending the parameter representation improves neighbourhood correspondence with the model outputs. This procedure requires $N_p$ information-imbalance evaluations for each target output space, whereas an exhaustive comparison of all non-empty subsets would require $2^{N_p}-1$ evaluations. Keeping the posterior samples, directions and candidate sets fixed also allows the same parameter representations to be assessed under both observation and forecasting conditions.

The minimum is interpreted within this family of nested sets. It identifies the set with the lowest information imbalance among those considered, but does not establish that every included direction is necessary or identify the smallest informative subset among all combinations. The method therefore provides a criterion for selecting a cut-off in the stiffness ordering, with the selected cut-off depending on the model outputs being considered.}

We perform the analysis using outputs computed over the observed data range and different forecasting intervals. The posterior samples and the identified parameter-space directions remain the same, while the model-output space changes with the target interval. This allows us to assess whether directions that are important over the observation interval remain important under extrapolation. The complete procedure is summarised in Algorithm~\ref{alg:method}.

\begin{algorithm}[H]
\caption{Characterisation of important parameter-space directions}
\label{alg:method}
\begin{algorithmic}[1]
\State Perform the analysis of model sloppiness using Algorithm~\ref{alg:sloppiness} to obtain $\{v_i,\lambda_i/\lambda_1\}_{i=1}^{N_p}$
\State Obtain $M$ posterior parameter samples, 
$\Theta=\{\theta^{(m)}\}_{m=1}^{M}$
\State Project the posterior samples onto each direction $v_i$ to obtain the eigenparameter sample vectors $\{\hat{\theta}_i\}_{i=1}^{N_p}$
\State Evaluate the noise-free model at each posterior sample over the selected target interval to construct the model-output space,
$Y=\{y_{\mathrm{model}}(\theta^{(m)},t)\}_{m=1}^{M}$
\For{$i=1,\ldots,N_p$}
    \State Construct the cumulative eigenparameter space
    $X=\hat{\theta}^{(i)}$
    \State Compute $\Delta_i=\Delta(X\to Y)$ using Algorithm~\ref{alg:information_imbalance}
\EndFor
\State Identify
$k=\arg\min_{i\in\{1,\ldots,N_p\}}\Delta_i$
\State Report the first $k$ directions as the selected set with the lowest information imbalance among the nested sets considered
\end{algorithmic}
\end{algorithm}

\section{Case Studies and Results} \label{sec:Case Studies and Results} 

In this work, we apply our method to seven models. We first consider simple models for which the expected importance of the parameter-space directions can be understood from the model structure. Across these examples, the method identifies important directions that are consistent with the known parameter relationships. For the non-sloppy models, including all directions improves the correspondence with model outputs. For the sloppy models, a smaller subset of directions is sufficient to capture this correspondence, while including further directions increases information imbalance. We then consider a more complex model for which the important parameter-space directions are not known in advance. This example allows us to examine the method in a more realistic setting. We present three representative models in the main text, comprising one simple non-sloppy model, one simple sloppy model, and one complex model. The remaining four simple models are presented in the supplementary material. Their results show qualitatively similar patterns to the corresponding non-sloppy and sloppy examples in the main text, providing further validation of the method.

\subsection{Simple Non-Sloppy Case: Sinusoidal Model} \label{sec:Simple Non-Sloppy Cases: Sinusoidal Model} 
\begin{figure}[htp!] 
\centering
\includegraphics[width=0.9\textwidth]{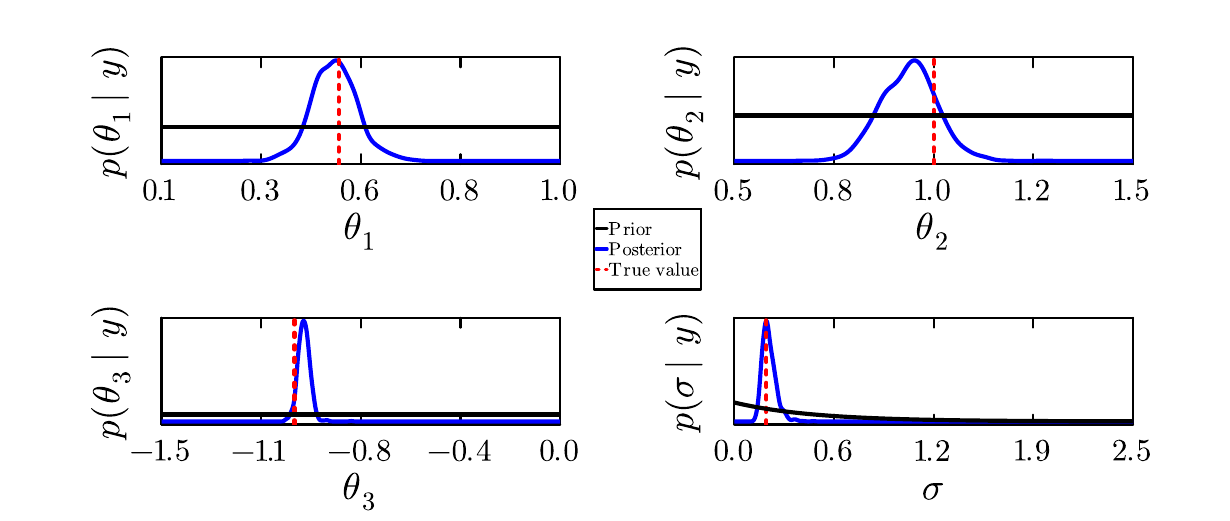}
\caption{Prior and posterior distributions for $\theta_1$, $\theta_2$, $\theta_3$, and $\sigma$ in the sinusoidal model. The black and blue curves denote the prior and posterior distributions, respectively, while the red dashed lines indicate the true parameter values.}
\label{Fig:Non_Sloppy_Posterior}
\end{figure}

\begin{figure}[htp!] 
\centering
\includegraphics[width=0.9\textwidth]{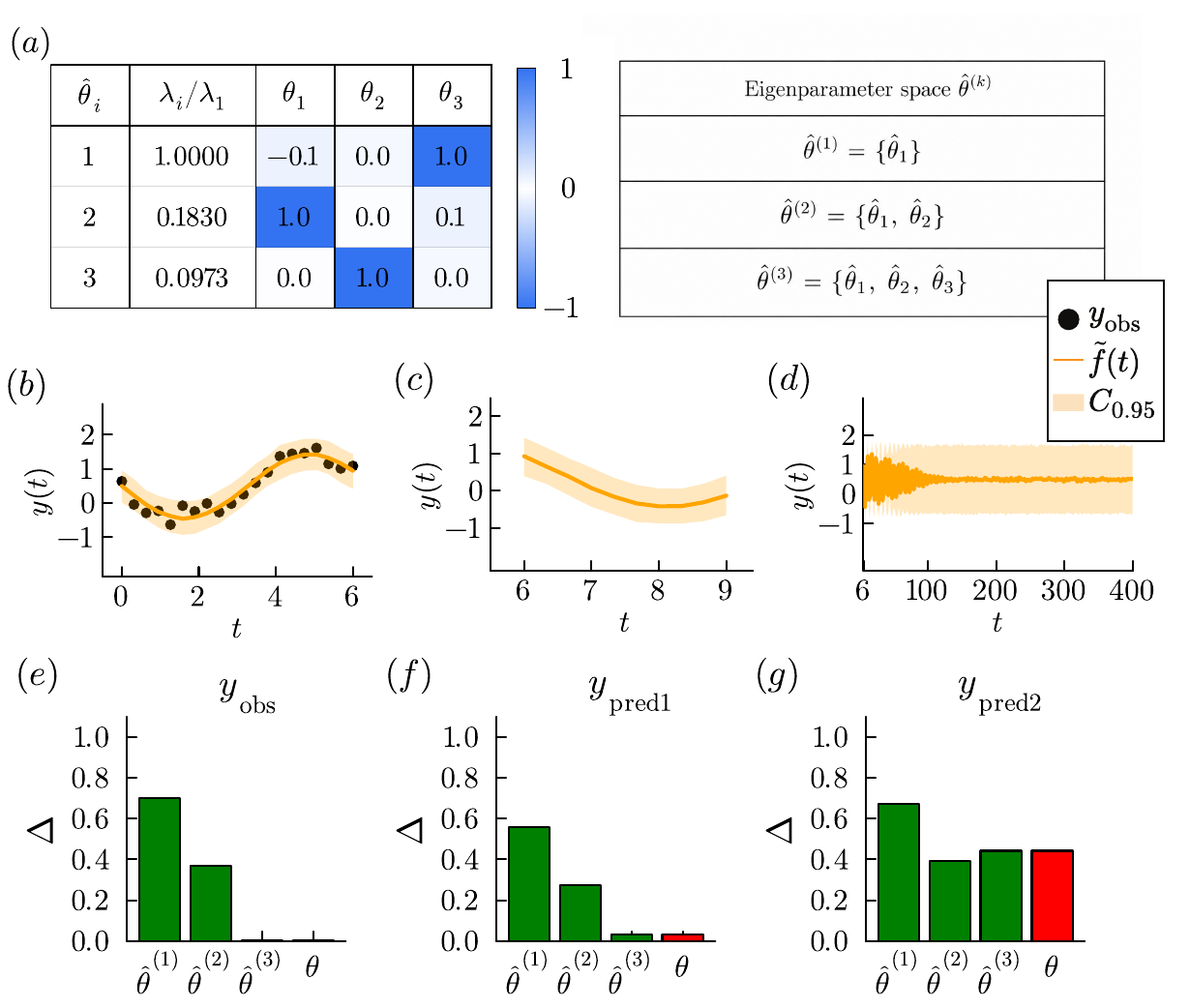}
\caption{Results for the non-sloppy sinusoidal model. (a) Normalised eigenvalues and corresponding normalised eigenvectors obtained from the analysis of model sloppiness, together with the eigenparameter spaces $\hat{\theta}^{(1)}$, $\hat{\theta}^{(2)}$, and $\hat{\theta}^{(3)}$ formed by progressively concatenating the eigenparameters for the information imbalance analysis. (b)--(d) Model outputs for the observation interval, the first forecasting interval, and the second forecasting interval, respectively. The black dots denote the observations, the orange line denotes the model output, and the shaded region denotes the 95\% credible interval. (e)--(g) Information imbalance $\Delta$ between the eigenparameter spaces in (a) and the deterministic model outputs generated from the posterior samples over the observation interval, the first forecasting interval, and the second forecasting interval corresponding to (b)--(d), respectively.}
\label{Fig:Non_Sloppy_Result}
\end{figure}

We begin with a simple non-sloppy sinusoidal model in which the model parameters are practically identifiable when the noise level is sufficiently controlled. We first define the deterministic model output as
\begin{equation}
\label{eq:sinusoidal model}
f(t;\theta) = \theta_1+\theta_2\sin(\theta_3 t), 
\end{equation}
with parameter vector $\theta = (\theta_1,\theta_2,\theta_3)^\top$. In this case study, we use synthetic observation data generated from the deterministic model with additive Gaussian noise:
\begin{equation}
\label{eq:quadratic_observation_model}
y_i = f(t_i;\theta) + \varepsilon_i,
\qquad
\varepsilon_i \sim \mathcal{N}(0,\sigma^2).
\end{equation}
Twenty equally spaced synthetic observations are generated over the interval $t \in [0,6]$ using Eq.~\eqref{eq:quadratic_observation_model}, with true parameter values $\theta = (0.5, 1.0, -1)^\top$ and the controlled observation noise level $\sigma = 0.2$, as shown by the black dots in Fig.~\ref{Fig:Non_Sloppy_Result}(b). The posterior distributions of $\theta$ and $\sigma$ are sampled using SMC, with uniform priors $\theta_1 \sim \mathcal{U}(0.1,2)$, $\theta_2 \sim \mathcal{U}(0.1,2)$, and $\theta_3 \sim \mathcal{U}(-2,2)$, and an exponential prior $\sigma \sim \mathrm{Exponential}(\mathrm{mean}=0.5)$ for the observation noise parameter, as shown in Fig.~\ref{Fig:Non_Sloppy_Posterior}.

The analysis of model sloppiness identifies three directions in parameter space, as shown in Fig.~\ref{Fig:Non_Sloppy_Result}(a). The directions are ordered according to their normalised eigenvalues $\lambda_i/\lambda_1$, while the entries under $\theta_1$, $\theta_2$, and $\theta_3$ represent the normalised contributions of each parameter to the corresponding direction. A larger absolute value indicates a stronger contribution of that parameter to the direction. Based on these contributions, the stiffest direction is mainly dominated by $\theta_3$, while the second and third directions are dominated by $\theta_1$ and $\theta_2$, respectively. The information imbalance shown in Fig.~\ref{Fig:Non_Sloppy_Result}(e) decreases as more directions are included, with the minimum $\Delta$ obtained when all three directions are included. {\cbl The set containing all three directions therefore provides the lowest information imbalance among the nested sets considered over the observation interval $t \in [0,6]$.} A similar behaviour is observed when the model is forecast over the interval $t \in [6,9]$, as shown in Fig.~\ref{Fig:Non_Sloppy_Result}(f), indicating that the relationship between the important parameter directions and the model outputs is largely preserved over this short forecasting interval.

However, this behaviour changes substantially for the much longer forecasting interval $t \in [6,400]$. As shown in Fig.~\ref{Fig:Non_Sloppy_Result}(b)--(c), the model outputs over $t \in [0,6]$ and $t \in [6,9]$ retain a clear sinusoidal structure, and the corresponding information imbalance results in Fig.~\ref{Fig:Non_Sloppy_Result}(e)--(f) exhibit a consistent decrease as additional important directions are included. In contrast, over $t \in [6,400]$, the prediction uncertainty increases substantially and the predicted output no longer retains a clear sinusoidal structure, as shown in Fig.~\ref{Fig:Non_Sloppy_Result}(d). At the same time, the information imbalance in Fig.~\ref{Fig:Non_Sloppy_Result}(g) no longer follows the decreasing pattern observed over the shorter time intervals. {\cbl This change in information imbalance indicates altered neighbourhood correspondence between the parameter representations and the simulated outputs over the longer forecasting interval. The wider credible interval separately indicates increased uncertainty within the fitted model.}

\newpage

\newpage

\subsection{Simple Sloppy Case: Logistic Growth Model} 
\label{sec:Simple Sloppy Cases} 
\begin{figure}[htp!] 
\centering
\includegraphics[width=0.9\textwidth]{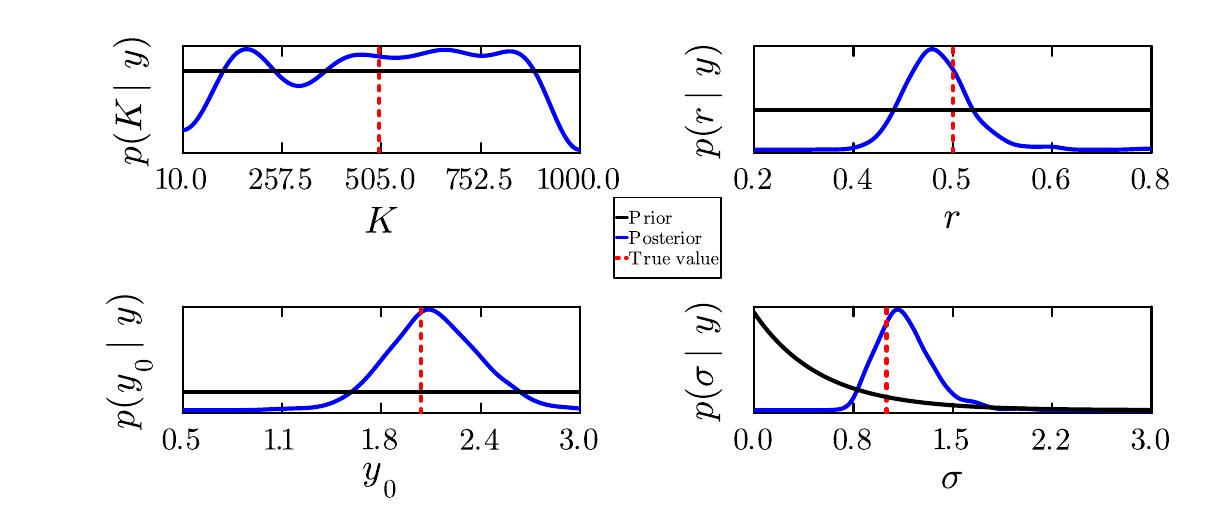}
\caption{Prior and posterior distributions for $K$, $r$, $y_0$, and $\sigma$ in the logistic growth model. The black and blue curves denote the prior and posterior distributions, respectively, while the red dashed lines indicate the true parameter values.}
\label{Fig:Sloppy_Posterior}
\end{figure}

\begin{figure}[htp!] 
\centering
\includegraphics[width=0.9\textwidth]{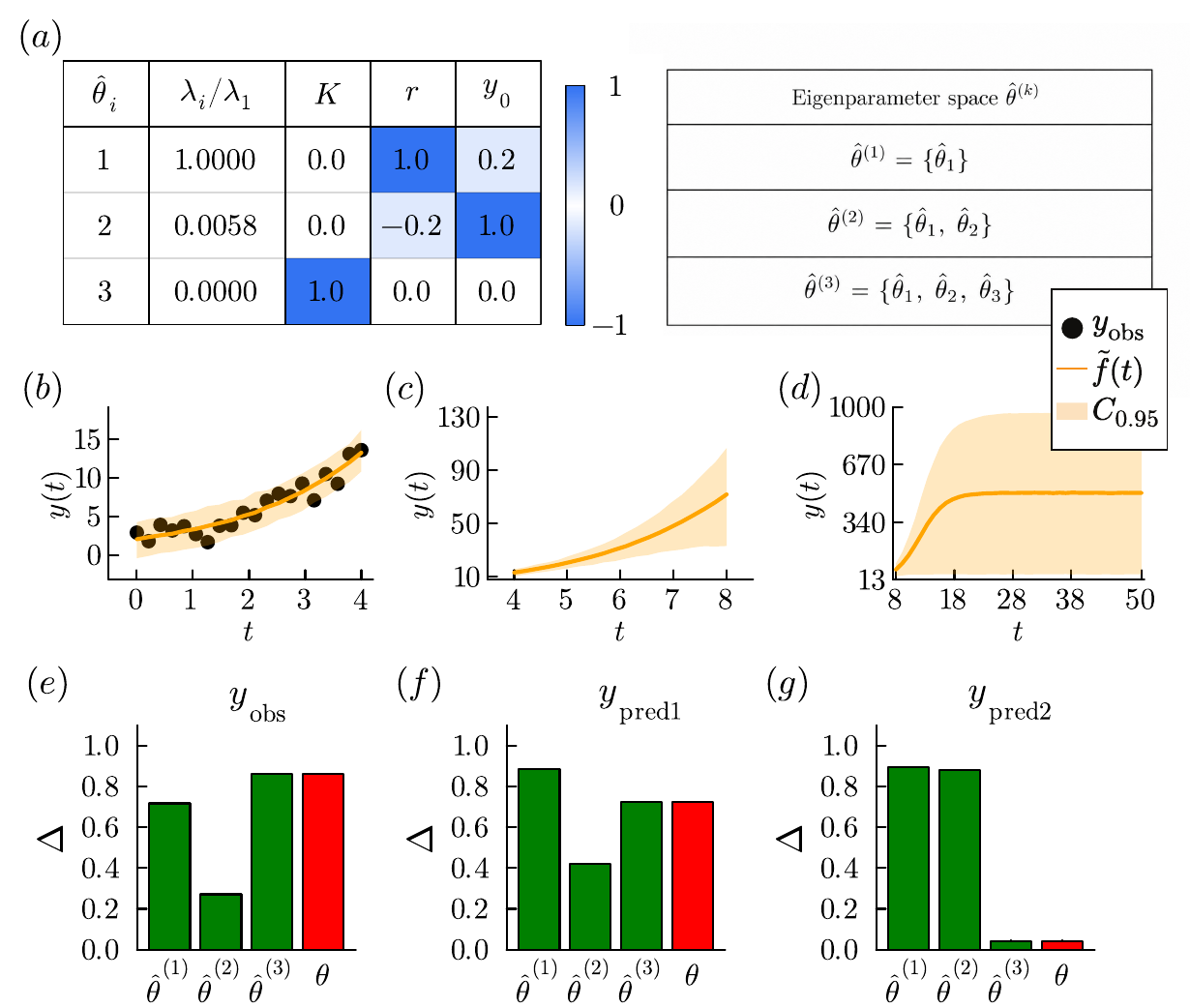}
\caption{Results for the sloppy logistic growth model. (a) Normalised eigenvalues and corresponding normalised eigenvectors obtained from the analysis of model sloppiness, together with the eigenparameter spaces $\hat{\theta}^{(1)}$, $\hat{\theta}^{(2)}$, and $\hat{\theta}^{(3)}$ formed by progressively concatenating the eigenparameters for the information imbalance analysis. (b)--(d) Model outputs for the observation interval, the first forecasting interval, and the second forecasting interval, respectively. The black dots denote the observations, the orange line denotes the model output, and the shaded region denotes the 95\% credible interval. (e)--(g) Information imbalance $\Delta$ between the eigenparameter spaces in (a) and the deterministic model outputs generated from the posterior samples over the observation interval, the first forecasting interval, and the second forecasting interval corresponding to (b)--(d), respectively.}
\label{Fig:Sloppy_Result}
\end{figure}

We consider a logistic growth model with additive Gaussian observation noise as a sloppy case study. We first define the deterministic model output as
\begin{equation}
\label{eq:logistic growth model}
f(t;\theta)
=
\frac{K}
{1+\left(\frac{K-y_0}{y_0}\right)e^{-rt}},
\end{equation}
with parameter vector $\theta = (K,r,y_0)^\top$. Here, $K$ denotes the carrying capacity, which determines the asymptotic value approached by the model output; $r$ denotes the intrinsic growth rate, which controls how rapidly the model output grows; and $y_0$ denotes the initial value of the model output at $t=0$. In this case study, we use synthetic observation data generated from the deterministic model with additive Gaussian noise:
\begin{equation}
\label{eq:logistic growth model noise}
y_i = f(t_i;\theta) + \varepsilon_i,
\qquad
\varepsilon_i \sim \mathcal{N}(0,\sigma^2).
\end{equation}
Twenty equally spaced synthetic observations are generated over the interval $t \in [0,4]$ using Eq.~\eqref{eq:logistic growth model noise}, with true parameter values $\theta = (500, 0.5, 2.0)^\top$ and observation noise level $\sigma = 1$, as shown by the black dots in Fig.~\ref{Fig:Sloppy_Result}(b). The posterior distributions of $\theta$ and $\sigma$ are sampled using SMC, with uniform priors $K \sim \mathcal{U}(10,1000)$, $r \sim \mathcal{U}(0.05,1.5)$, and $y_0 \sim \mathcal{U}(0.5,20)$, and an exponential prior $\sigma \sim \mathrm{Exponential}(\mathrm{mean}=0.5)$ for the observation noise parameter, as shown in Fig.~\ref{Fig:Sloppy_Posterior}. As expected, since the observation data are collected during the early stage of the simulation, only limited information about the carrying capacity $K$ is available from the observations. Consequently, the posterior distribution of $K$ remains relatively flat compared with those of the other model parameters.

The analysis of model sloppiness identifies three directions in parameter space, as shown in Fig.~\ref{Fig:Sloppy_Result}(a). The stiffest direction is mainly dominated by $r$, the second stiffest direction is mainly dominated by $y_0$, and the sloppiest direction is dominated by $K$. Since the observation data provide relatively little information about $K$, the direction $\hat{\theta}_{3}$, which is dominated by $K$, is expected to make little contribution to the variation in model output over the observation interval. This behaviour is well captured by the information imbalance result in Fig.~\ref{Fig:Sloppy_Result}(e), where the minimum information imbalance is obtained when the first two directions, dominated by $r$ and $y_0$, are included. The information imbalance then increases when the third direction $\hat{\theta}_{3}$ is included, indicating that this direction contributes little additional information over the observation interval.

When considering the short-term prediction over $t \in [4,8]$, variation in $K$ begins to have a greater influence on the model output as the trajectory approaches the carrying capacity, although it remains below the carrying capacity, as shown in Fig.~\ref{Fig:Sloppy_Result}(c). A similar pattern is therefore observed in the information imbalance result in Fig.~\ref{Fig:Sloppy_Result}(f), where the minimum is still obtained when the first two directions are included and increases when the third direction is added. However, the information imbalance obtained after including the third direction is lower than that observed over the observation interval, suggesting that the contribution of the $K$-dominated direction has begun to increase.

{\cbl Over the longer forecasting interval $t \in [8,50]$, the model outputs approach their carrying capacities and become increasingly dependent on $K$, as shown in Fig.~\ref{Fig:Sloppy_Result}(d). Information imbalance decreases substantially when the third direction, which is dominated by $K$, is included, giving the lowest value among the nested sets considered in Fig.~\ref{Fig:Sloppy_Result}(g). This is consistent with the increasing influence of $K$ on the long-term model outputs. However, the 95\% credible interval remains wide because $K$ is poorly constrained by the observed data. The low information imbalance indicates that nearby samples in the selected parameter representation tend to produce nearby simulated outputs, even though the outputs across all posterior samples remain widely dispersed. This example therefore illustrates a change in the parameter--output relationship under extrapolation.}

\newpage

\subsection{Coral-Calcification Model} 
\label{sec:Coral-Calcification Model} 
The final model considered in this work is the coral calcification model developed by \citet{galli2018atp}. It describes a range of chemical and physiological processes involved in coral calcification and predicts calcification rates under specified environmental conditions. We consider the full model with 20 unknown parameters, as subsequently studied by \citet{vollert2023strategic}. The posterior parameter samples obtained in that study are used directly, without recalibrating the model.

Following the parameterisation used by \citet{vollert2023strategic}, we log-transform the posterior parameter samples before performing the analysis of model sloppiness. The parameters are positive and span different orders of magnitude, so the transformation reduces differences in parameter scale. In this parameterisation, linear combinations of the log-transformed parameters correspond to multiplicative combinations of the original parameters. These multiplicative combinations can therefore be represented by the directions identified through the analysis of model sloppiness.

We also apply our method to the 12-parameter reduced coral calcification model introduced by \citet{vollert2023strategic}. For both models, we examine the important directions under the environmental conditions represented by the observed data and under additional conditions used for extrapolation. The coral model predicts a steady-state calcification rate for a specified set of environmental conditions. Extrapolation therefore involves evaluating the model under new environmental conditions rather than extending a time interval, as in the previous time-dependent examples. The synthetic prediction conditions are described in Section~S4 and listed in Table~S1 of the Supplementary Material. These conditions are used to assess whether the directions identified as important under the observed conditions remain important under extrapolation.

\begin{figure}[htp!] 
\centering
\includegraphics[width=0.9\textwidth]{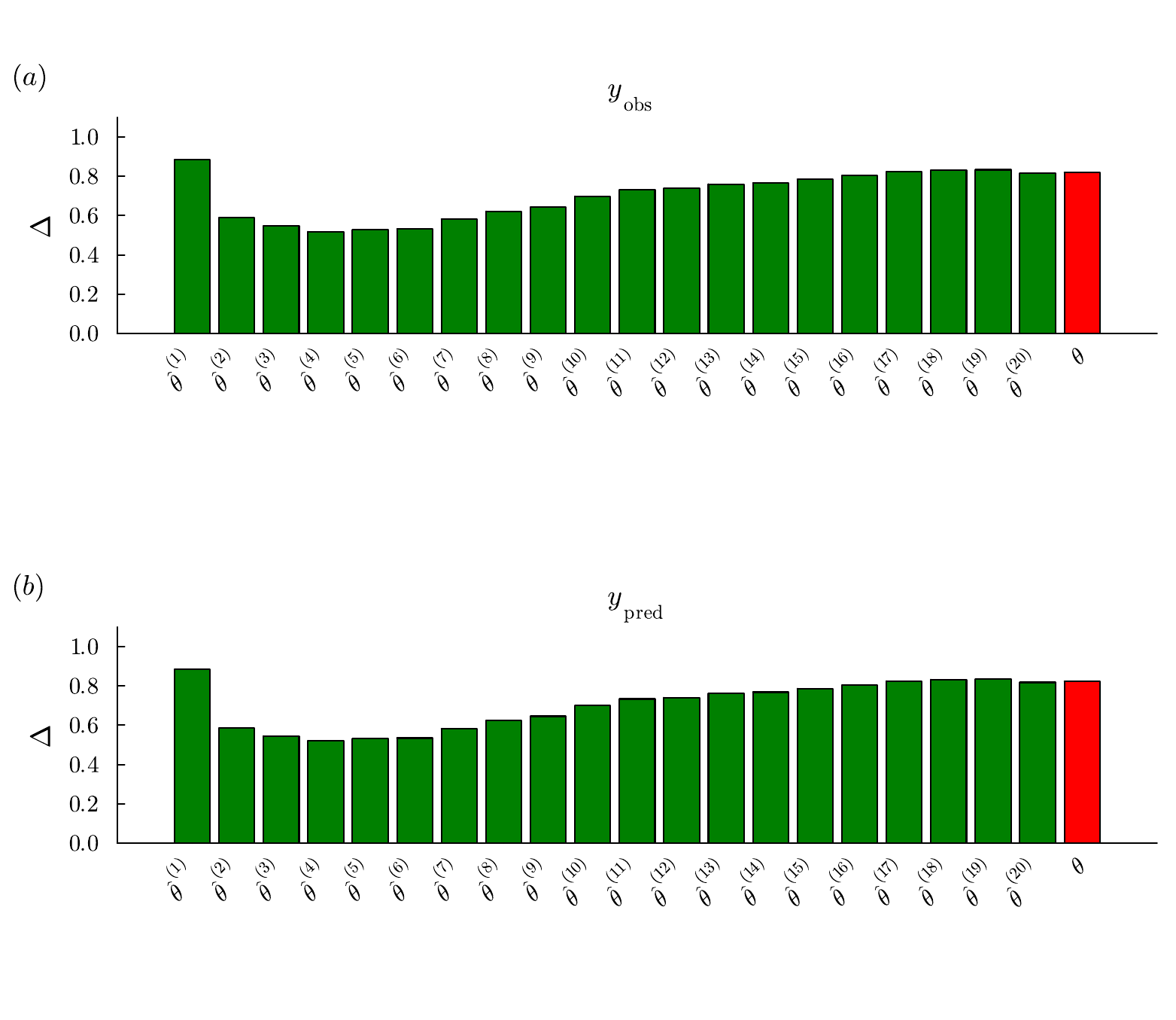}
\caption{Information imbalance for the 20-parameter coral calcification model. (a) Information imbalance under the environmental conditions corresponding to the observed data. (b) Information imbalance under the environmental conditions representing the prediction scenario.}
\label{Fig:Coral_Original}
\end{figure}

\begin{figure}[htp!] 
\centering
\includegraphics[width=0.9\textwidth]{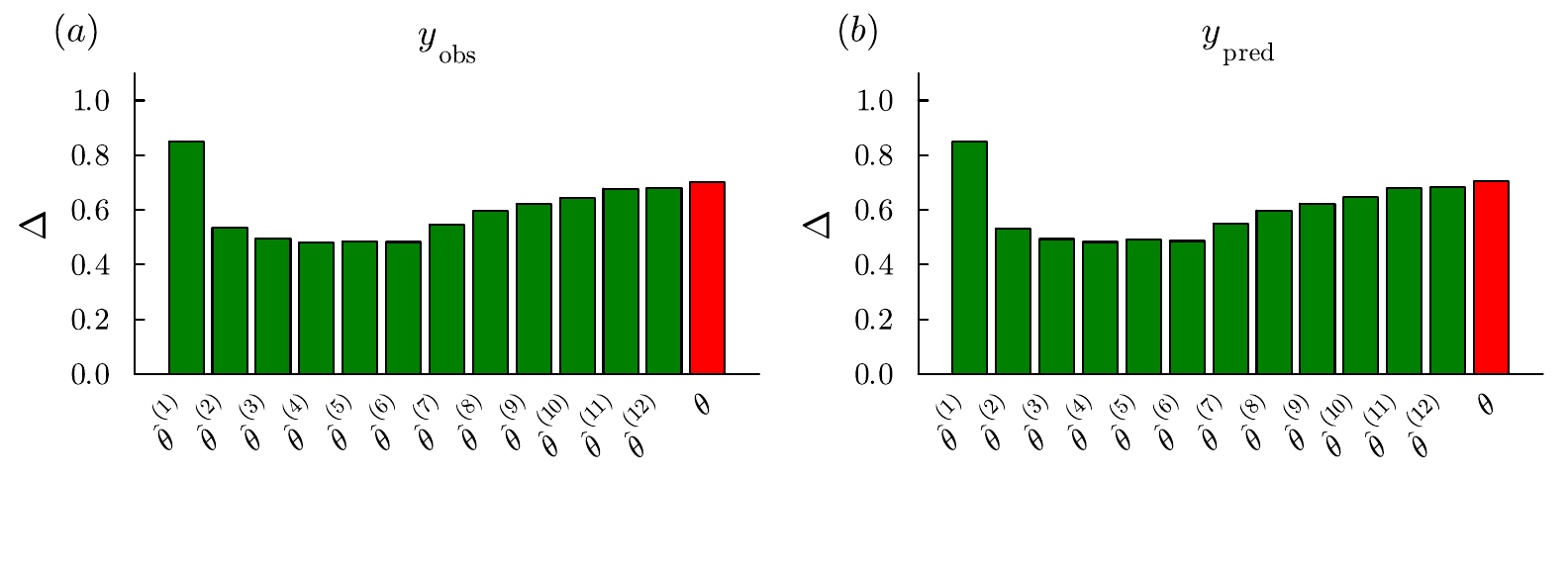}
\caption{Information imbalance for the 12-parameter coral calcification model. (a) Information imbalance under the environmental conditions corresponding to the observed data. (b) Information imbalance under the environmental conditions representing the prediction scenario.}
\label{Fig:Coral_Reduced}
\end{figure}

For the full 20-parameter model, Fig.~\ref{Fig:Coral_Original}(a) and (b) show similar information-imbalance patterns under the observed and extrapolation conditions. In both cases, information imbalance reaches a clear minimum when the first four directions are included. {\cbl Under our selection criterion, the set containing the four stiffest directions is therefore selected from the nested sets considered.} The number of parameters contributing predominantly to these directions is also smaller than the 12 parameters retained in the reduced model. {\cbl For the reduced 12-parameter model, Fig.~\ref{Fig:Coral_Reduced}(a) and (b) show a shallow minimum across the nested sets containing the first four to six directions under both the observed and extrapolation conditions.}

\newpage

\newpage

\section{Discussion} 
\label{sec:Conclusion}
In this work, we present a new method for identifying which parameter-space directions obtained through the analysis of model sloppiness are important for describing variation in specified model outputs. The method combines the analysis of model sloppiness~\citep{monsalve2022analysis} with information imbalance~\citep{glielmo2022ranking}. The former identifies directions and orders them from stiffest to sloppiest. For the information imbalance calculation, posterior parameter samples are projected onto these directions to obtain eigenparameter values. Corresponding model outputs are generated using the same posterior samples. We progressively include eigenparameters in this order and compute information imbalance from the resulting eigenparameter space to the model output space. Lower values indicate that neighbouring samples in the eigenparameter space tend to produce similar outputs. A decrease therefore supports including the additional direction, whereas an increase indicates that its inclusion worsens this correspondence. The set with the lowest information imbalance provides our estimate of the important directions among the sets considered.

The main text presents a three-parameter non-sloppy model, a three-parameter sloppy model, and a 20-parameter coral calcification model together with its 12-parameter reduced model~\citep{galli2018atp,vollert2023strategic}. Four additional simple models, comprising two sloppy and two non-sloppy models, are presented in the supplementary material. For the simple models, the identified important directions are consistent with the parameter dependencies expected from the model structure. The examples also demonstrate that the importance of these directions can change under extrapolation. {\cbl In the sinusoidal model, the set containing all three directions minimises information imbalance over the observation and short forecasting intervals, whereas the set containing the first two directions gives the minimum over the longer forecasting interval. In the logistic growth model, the selected set changes from the first two directions to all three as the carrying capacity becomes more influential at longer times. These results demonstrate that the cut-off selected within the stiffness ordering can change with the forecasting interval, reflecting changes in the correspondence between parameter representations and model outputs.}

Future work could explore a possible link between intrinsic dimension and the directions identified by the analysis of model sloppiness. Intrinsic dimension describes how many independent variables are needed to represent the structure of a dataset~\citep{fukunaga2013introduction,camastra2016intrinsic}. We could estimate this quantity from posterior parameter samples using existing methods~\citep{facco2017estimating,ceruti2014danco,denti2022generalized} and compare it with the number of important directions identified by our method. This would help investigate whether intrinsic dimension can indicate how many directions are needed to describe variation in model outputs. Further work could then examine how the structure of the posterior samples relates to these important directions.

For both coral calcification models, information imbalance reaches its minimum when the first four stiffest directions are included under the environmental conditions considered. This finding suggests that these directions provide a compact representation of the parameter variation relevant to the predicted calcification rates. It also motivates investigating whether further mechanistic simplification is possible. Each direction combines changes in multiple parameters, so identifying four important directions does not directly specify which mechanisms can be simplified. The 12-parameter model developed by \citet{vollert2023strategic} was obtained through mechanistic simplification rather than direct removal of individual parameters. Future work could investigate whether the directions identified by our method can guide further simplification. Any resulting model would need to be assessed for its ability to reproduce the selected outputs across the relevant observation and extrapolation conditions.

Further work could assess the method across a broader range of observation models and models with discrete or stochastic outputs. The information imbalance calculation itself does not assume Gaussian observation noise. It requires corresponding representations of parameter samples and model outputs, together with suitable distance measures~\citep{glielmo2022ranking}. For stochastic models, repeated simulations or appropriate distributional summaries may be needed to distinguish variation caused by parameter uncertainty from variation generated by the stochastic dynamics. The choice of output representation and distance measure would therefore need to be assessed for each application.

The directions identified as important are conditional on the selected outputs, parameter samples and distance measures. The sequential procedure also compares sets ordered from stiffest to sloppiest, rather than all possible combinations of directions. These considerations define the scope of the conclusions drawn from the method. The method provides a systematic way to assess which of these sets best describes variation in specified outputs, both under the conditions represented by the observations and under extrapolation.

\newpage
\bibliographystyle{plainnat}
\bibliography{arxiv/references}

\end{document}

%\linenumbers

\maketitle
\newpage 

\tableofcontents

\newpage
\section{Adaptive Sequential Monte Carlo Sampling}
Posterior samples were generated using an adaptive sequential Monte Carlo (SMC) algorithm. The SMC procedure constructs a sequence of tempered distributions that gradually transitions from the prior distribution to the posterior distribution. At tempering level \(t\), the target distribution is defined as
\begin{equation}
    \pi_t(\boldsymbol{\theta})
    \propto
    \pi(\boldsymbol{\theta})
    p(\boldsymbol{y}\mid\boldsymbol{\theta})^{\gamma_t},
\end{equation}
where \(\pi(\boldsymbol{\theta})\) is the prior distribution, \(p(\boldsymbol{y}\mid\boldsymbol{\theta})\) is the likelihood, and
\[
0=\gamma_0<\gamma_1<\cdots<\gamma_T=1
\]
is an adaptively determined sequence of temperatures.

Initially, \(N\) particles are sampled independently from the prior distribution and assigned equal weights. At each SMC iteration, the next temperature \(\gamma_{t+1}\) is selected such that the effective sample size (ESS) after reweighting is equal to a prescribed threshold \(E\). The ESS is defined as
\begin{equation}
    \operatorname{ESS}
    =
    \frac{1}
    {\sum_{i=1}^{N}\left(w^{(i)}\right)^2}.
\end{equation}
If the ESS obtained by setting \(\gamma_{t+1}=1\) remains greater than \(E\), the final temperature is used directly. Otherwise, \(\gamma_{t+1}\) is determined numerically by solving
\begin{equation}
    \operatorname{ESS}(\gamma_{t+1})=E.
\end{equation}

The particle weights are subsequently updated according to
\begin{equation}
    w^{(i)}
    \propto
    w^{(i)}
    \exp\left[
    (\gamma_{t+1}-\gamma_t)
    \ell(\boldsymbol{\theta}^{(i)})
    \right],
\end{equation}
where \(\ell(\boldsymbol{\theta}^{(i)})\) denotes the log-likelihood associated with the \(i\)-th particle. The weights are then normalised such that
\[
\sum_{i=1}^{N} w^{(i)}=1.
\]

Following reweighting, the particles are resampled according to their updated weights and the weights are reset to \(1/N\). To reduce particle duplication introduced by the resampling step, random-walk Metropolis--Hastings moves are subsequently applied in a transformed parameter space. The proposal covariance matrix is estimated using the empirical covariance of the transformed particle population,
\begin{equation}
    \boldsymbol{\Sigma}_{\mathrm{RW}}
    =
    \operatorname{Cov}
    \left(
    \{\boldsymbol{z}^{(i)}\}_{i=1}^{N}
    \right),
\end{equation}
where
\[
\boldsymbol{z}^{(i)}
=
T(\boldsymbol{\theta}^{(i)})
\]
denotes the transformed \(i\)-th particle.

An initial \(S\) Metropolis--Hastings iterations are performed for each particle to estimate the acceptance probability \(p\). The total number of MCMC iterations is then adaptively determined as
\begin{equation}
    R
    =
    \left\lceil
    \frac{\log(c)}
    {\log(1-p)}
    \right\rceil,
\end{equation}
where \(c\) controls the probability that a particle does not move during the MCMC rejuvenation step. The remaining \(R-S\) Metropolis--Hastings iterations are then performed. The number of initial trial iterations used in the subsequent SMC iteration is updated as
\begin{equation}
    S
    =
    \left\lfloor
    \frac{R}{2}
    \right\rfloor.
\end{equation}

The reweighting, resampling, and MCMC rejuvenation steps are repeated until \(\gamma_t=1\). At this point, the tempered target distribution is equal to the posterior distribution, and the particles are transformed back to the original parameter space. The complete SMC procedure is summarised in Algorithm~\ref{alg:smc}.

For all SMC analyses in this work, \(N=1000\) particles were used, with the effective sample size threshold set to \(E=N/2=500\). The adaptation constant was set to \(c=0.01\), and the initial number of trial MCMC iterations was set to \(S=2\).

\begin{algorithm}[H]
\caption{Adaptive Sequential Monte Carlo Sampling}
\label{alg:smc}
\begin{algorithmic}[1]

\Require Number of particles \(N\), ESS threshold \(E\), adaptation constant \(c\)
\Ensure Posterior samples \(\{\boldsymbol{\theta}^{(i)}\}_{i=1}^{N}\)

\State Sample
\(\boldsymbol{\theta}^{(i)}\sim\pi(\boldsymbol{\theta})\),
\(i=1,\ldots,N\)

\State Evaluate
\(\ell^{(i)}
=
\log p(\boldsymbol{y}\mid\boldsymbol{\theta}^{(i)})\)

\State Transform particles:
\(\boldsymbol{z}^{(i)}
=
T(\boldsymbol{\theta}^{(i)})\)

\State Set
\(w^{(i)}=1/N\),
\(\gamma_0=0\), and \(S=2\)

\While{\(\gamma_t<1\)}

    \State Select
    \(\gamma_{t+1}\in(\gamma_t,1]\)
    such that
    \(\operatorname{ESS}(\gamma_{t+1})=E\);
    set \(\gamma_{t+1}=1\) if
    \(\operatorname{ESS}(1)>E\)

    \State Update and normalise
    \[
    w^{(i)}
    \propto
    w^{(i)}
    \exp\left[
    (\gamma_{t+1}-\gamma_t)\ell^{(i)}
    \right]
    \]

    \State Resample particles according to
    \(\{w^{(i)}\}_{i=1}^{N}\)
    and reset \(w^{(i)}=1/N\)

    \State Set
    \[
    \boldsymbol{\Sigma}_{\mathrm{RW}}
    =
    \operatorname{Cov}
    \left(
    \{\boldsymbol{z}^{(i)}\}_{i=1}^{N}
    \right)
    \]

    \State Perform \(S\) random-walk Metropolis--Hastings moves
    and estimate the acceptance probability \(p\)

    \State Set
    \[
    R
    =
    \left\lceil
    \frac{\log(c)}
    {\log(1-p)}
    \right\rceil
    \]

    \State Perform the remaining \(R-S\)
    Metropolis--Hastings moves

    \State Set
    \(S=\lfloor R/2\rfloor\)
    and
    \(\gamma_t\gets\gamma_{t+1}\)

\EndWhile

\State Transform particles back:
\[
\boldsymbol{\theta}^{(i)}
=
T^{-1}(\boldsymbol{z}^{(i)})
\]

\State \Return
\(\{\boldsymbol{\theta}^{(i)}\}_{i=1}^{N}\)

\end{algorithmic}
\end{algorithm}

\newpage 
\section{Case Studies: Non-Sloppy Models}

\subsection{Polynomial Model}
\label{sec:Non-Sloppy Case 1} 
\begin{figure}[htp!] 
\centering
\includegraphics[width=0.9\textwidth]{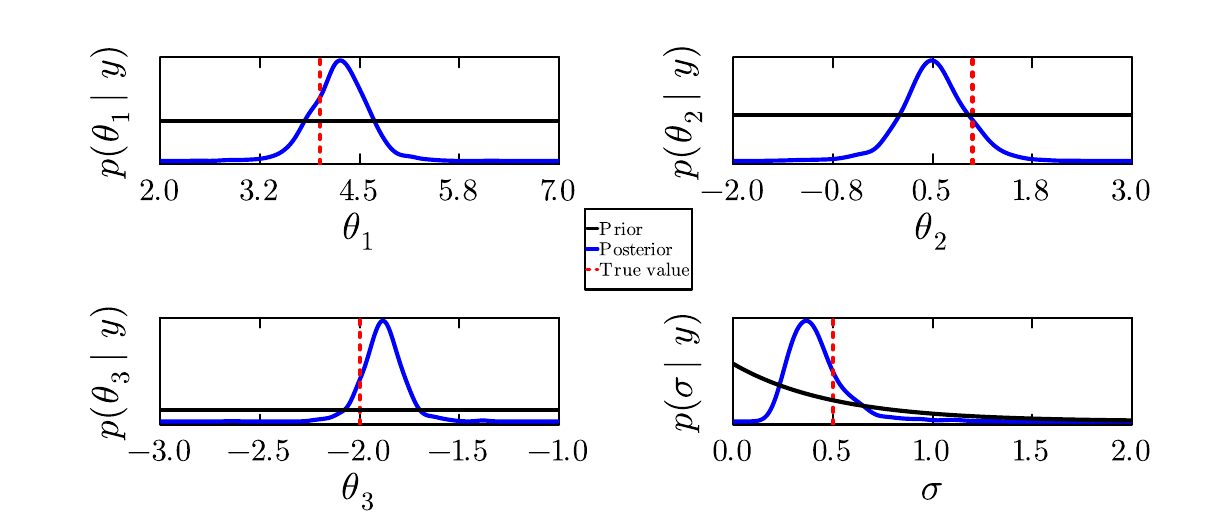}
\caption{Prior and posterior distributions for $\theta_1$, $\theta_2$, $\theta_3$, and $\sigma$ in the polynomial model. The black and blue curves denote the prior and posterior distributions, respectively, while the red dashed lines indicate the true parameter values.}
\label{Fig:Non_Sloppy_Posterior1}
\end{figure}

\begin{figure}[htp!] 
\centering
\includegraphics[width=0.9\textwidth]{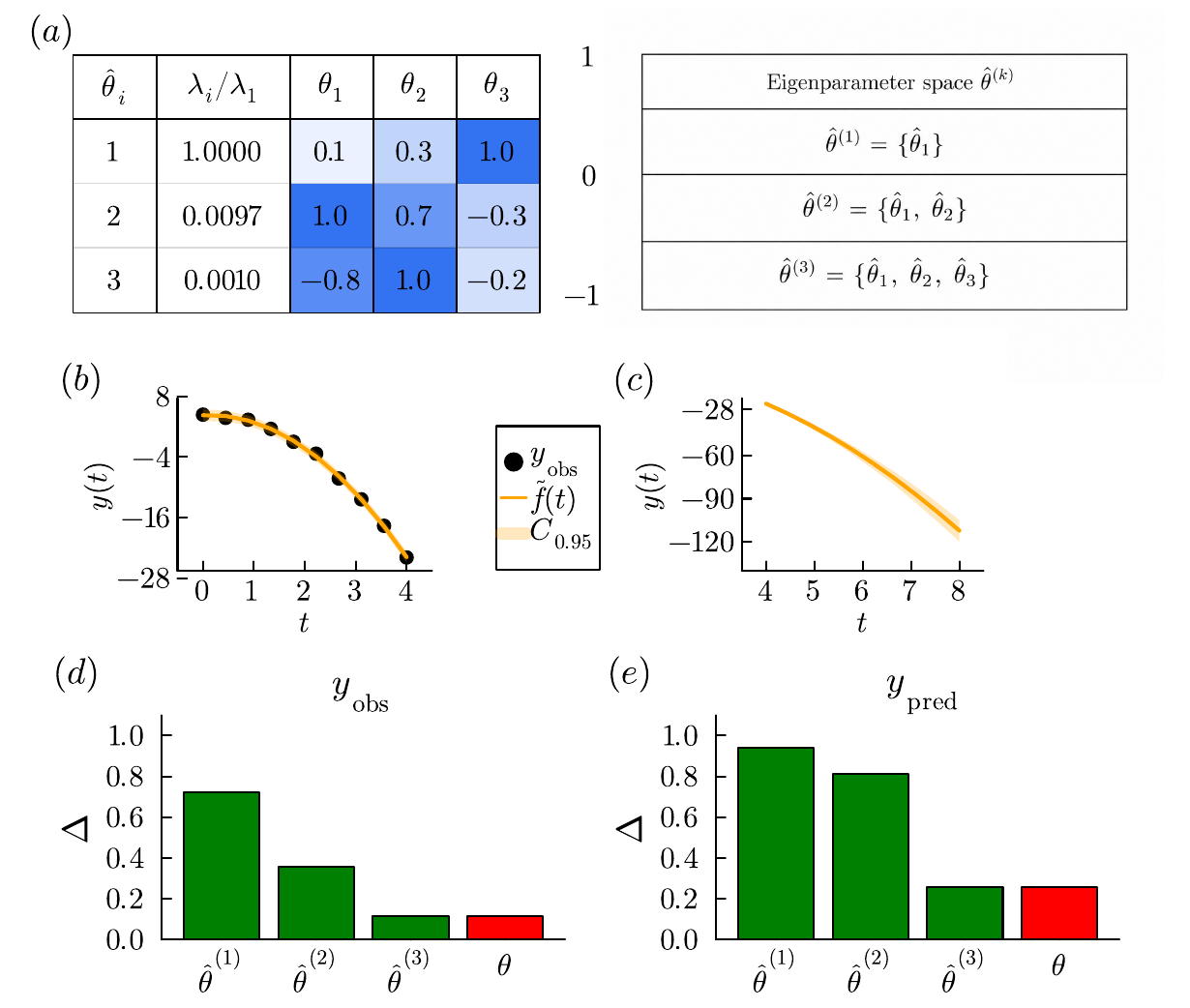}
\caption{Results for the non-sloppy polynomial model. (a) Normalised eigenvalues and corresponding normalised eigenvectors obtained from the analysis of model sloppiness, together with the eigenparameter spaces $\hat{\theta}^{(1)}$, $\hat{\theta}^{(2)}$, and $\hat{\theta}^{(3)}$ formed by progressively concatenating the eigenparameters for the information imbalance analysis. (b) and (c) Model outputs for the observation interval and prediction interval, respectively. The black dots denote the observations, the orange line denotes the model output, and the shaded region denotes the 95\% credible interval. (d) and (e) Information imbalance $\Delta$ between the eigenparameter spaces in (a) and the deterministic model outputs generated from the posterior samples over the observation interval and the prediction interval corresponding to (b) and (c), respectively.}
\label{Fig:Non_Sloppy_Result1}
\end{figure}

The second-order polynomial model is structurally identifiable and can also be practically identifiable when the noise level is sufficiently controlled. We first define the deterministic model output as
\begin{equation}
\label{eq:quadratic_model}
f(t;\theta) = \theta_1 + \theta_2 t + \theta_3 t^2,
\end{equation}
with parameter vector $\theta = (\theta_1,\theta_2,\theta_3)^\top$. In this case study, we use synthetic observation data generated from the deterministic model with additive Gaussian noise:
\begin{equation}
\label{eq:quadratic_observation_model}
y_i = f(t_i;\theta) + \varepsilon_i,
\qquad
\varepsilon_i \sim \mathcal{N}(0,\sigma^2).
\end{equation}
Ten equally spaced synthetic observations are generated over the interval $t \in [0,4]$ using Eq.~\eqref{eq:quadratic_observation_model}, with deterministic parameter values $\theta = (4,1.0,-2)^\top$ and the controlled observation noise level $\sigma = 0.5$, as shown by the black dots in Fig.~\ref{Fig:Non_Sloppy_Result1}(b). The posterior distributions of $\theta$ and $\sigma$ are sampled using SMC, with uniform priors $\theta_i \sim \mathcal{U}(0,10)$ for each component of $\theta$ and an exponential prior $\sigma \sim \mathrm{Exponential}(\mathrm{mean}=0.5)$ for the observation noise parameter, as shown in Fig.~\ref{Fig:Non_Sloppy_Posterior1}.

The analysis of model sloppiness identifies three directions in parameter space, as shown in Fig.~\ref{Fig:Non_Sloppy_Result1}(a). Consistent with the results presented in the main text, as more eigenparameters are included in the $X$ space, the $X$ space becomes increasingly informative about the $Y$ space, leading to a decrease in $\Delta$, as shown in Fig.~\ref{Fig:Non_Sloppy_Result1}(d). The same behaviour is observed when the model is forecast over the interval $t \in [4,8]$, as shown in Fig.~\ref{Fig:Non_Sloppy_Result1}(e).
\newpage

\newpage

\subsection{MAR(1)}
\label{sec:Non-Sloppy Case 3} 
The MAR(1) model with additive Gaussian observation noise considered is defined as
\begin{equation}
\alpha_t = A + B\alpha_{t-1},
\end{equation}
where
\begin{equation}
A =
\begin{pmatrix}
0\\
0
\end{pmatrix},
\qquad
B =
\begin{pmatrix}
\theta_1 & \theta_2\\
\theta_3 & \theta_4
\end{pmatrix},
\end{equation}
and the initial state is given by
\begin{equation}
\alpha_0 =
\begin{pmatrix}
-0.9\\
-1.8
\end{pmatrix}.
\end{equation}
The synthetic observation data are generated according to
\begin{equation}
\label{eq:MAR(1)_noise}
y_t = \alpha_t + \varepsilon_t,
\end{equation}
where
\begin{equation}
\varepsilon_t \sim \mathcal{N}(0,H),
\qquad
H =
\begin{pmatrix}
\sigma_1^{2} & 0\\
0 & \sigma_2^{2}
\end{pmatrix}.
\end{equation}
Here,  $\theta = (\theta_1,\theta_2,\theta_3,\theta_4)^\top$ determine the dynamics of the MAR(1) model through the transition matrix $B$, while $\sigma_1$ and $\sigma_2$ represent the observation-error variances of the two model outputs, respectively. 

\begin{figure}[htp!] 
\centering
\includegraphics[width=0.9\textwidth]{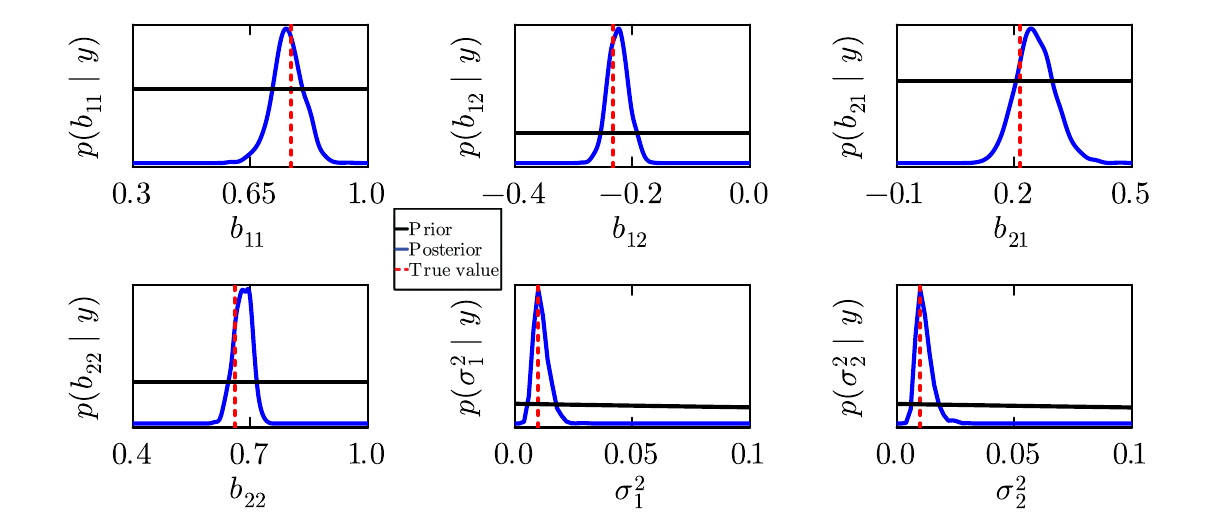}
\caption{Prior and posterior distributions for $b_{11}$, $b_{12}$, $b_{21}$, $b_{22}$, $\sigma_{1}^{2}$ and $\sigma_{2}^{2}$ in the MAR(1) model. The black and blue curves denote the prior and posterior distributions, respectively, while the red dashed lines indicate the true parameter values.}
\label{Fig:Non_Sloppy_Posterior2}
\end{figure}

\begin{figure}[htp!] 
\centering
\includegraphics[width=0.9\textwidth]{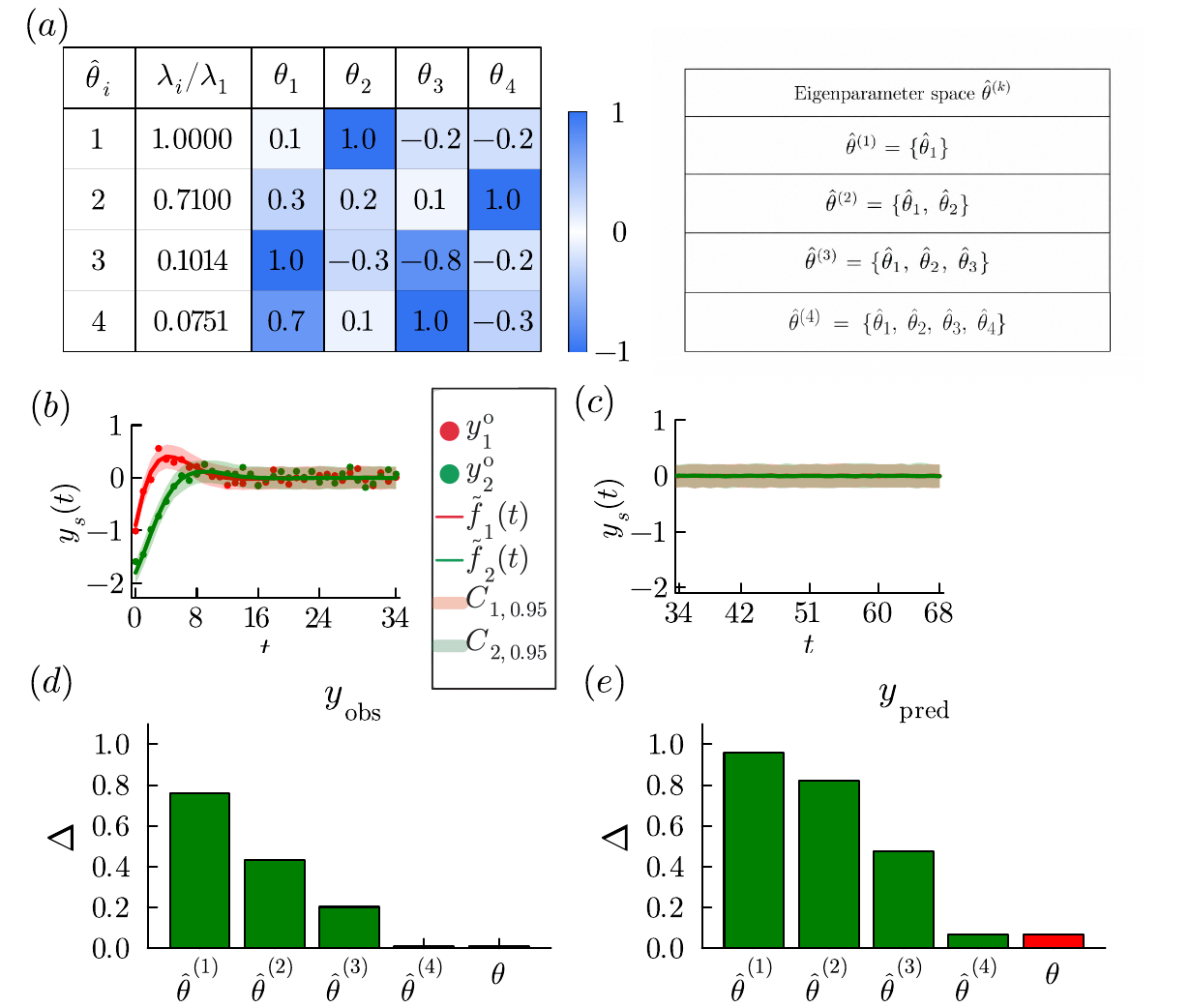}
\caption{Results for the MAR(1) model. (a) Normalised eigenvalues and corresponding normalised eigenvectors obtained from the analysis of model sloppiness, together with the eigenparameter spaces $\hat{\theta}^{(1)}$, $\hat{\theta}^{(2)}$, $\hat{\theta}^{(3)}$ and $\hat{\theta}^{(4)}$ formed by progressively concatenating the eigenparameters for the information imbalance analysis. (b) and (c) Model outputs for the observation interval and prediction interval, respectively. The dots denote the observations, the line denotes the model output, and the shaded region denotes the 95\% credible interval. (d) and (e) Information imbalance $\Delta$ between the eigenparameter spaces in (a) and the deterministic model outputs generated from the posterior samples over the observation interval and the prediction interval corresponding to (b) and (c), respectively.}
\label{Fig:Non_Sloppy_Result2}
\end{figure}

Synthetic observations were generated from $t=1$ to $t=34$ using Eq.~\eqref{eq:MAR(1)_noise}, with deterministic parameter values $\theta = (0.771, -0.233, 0.215, 0.6601)^\top$ and observation noise levels $\sigma_1 = 0.01$ and $\sigma_2 = 0.01$, as shown by the black dots in Fig.~\ref{Fig:Non_Sloppy_Result2}(b). Under this model setup, the MAR(1) model is both structurally and practically identifiable. The posterior distributions of $\theta$, $\sigma_1$, and $\sigma_2$ were sampled using SMC, with uniform priors $\theta_i \sim \mathcal{U}(-1,1)$ for each component of $\theta$ and exponential priors $\sigma_1 \sim \mathrm{Exponential}(\mathrm{mean}=0.5)$ and $\sigma_2 \sim \mathrm{Exponential}(\mathrm{mean}=0.5)$ for the observation noise parameters, as shown in Fig.~\ref{Fig:Non_Sloppy_Posterior2}.

The analysis of model sloppiness identifies four directions in parameter space, as shown in Fig.~\ref{Fig:Non_Sloppy_Result2}(a). The information imbalance shown in Fig.~\ref{Fig:Non_Sloppy_Result2}(d) decreases as more directions are included, with the minimum $\Delta$ obtained when all four directions are included, indicating that all four directions are important for model behaviour from $t=1$ to $t=34$. The same behaviour is observed when the model is forecast from $t=35$ to $t=68$, as shown in Fig.~\ref{Fig:Non_Sloppy_Result2}(e). This suggests that, for this MAR(1) model, all four directions remain informative not only for the fitting output but also for the forecast output over the considered time interval.

\newpage

\newpage

\section{Case Studies: Sloppy Models}

\subsection{Linear Model}
\label{sec:Sloppy Case 1} 
\begin{figure}[htp!] 
\centering
\includegraphics[width=0.9\textwidth]{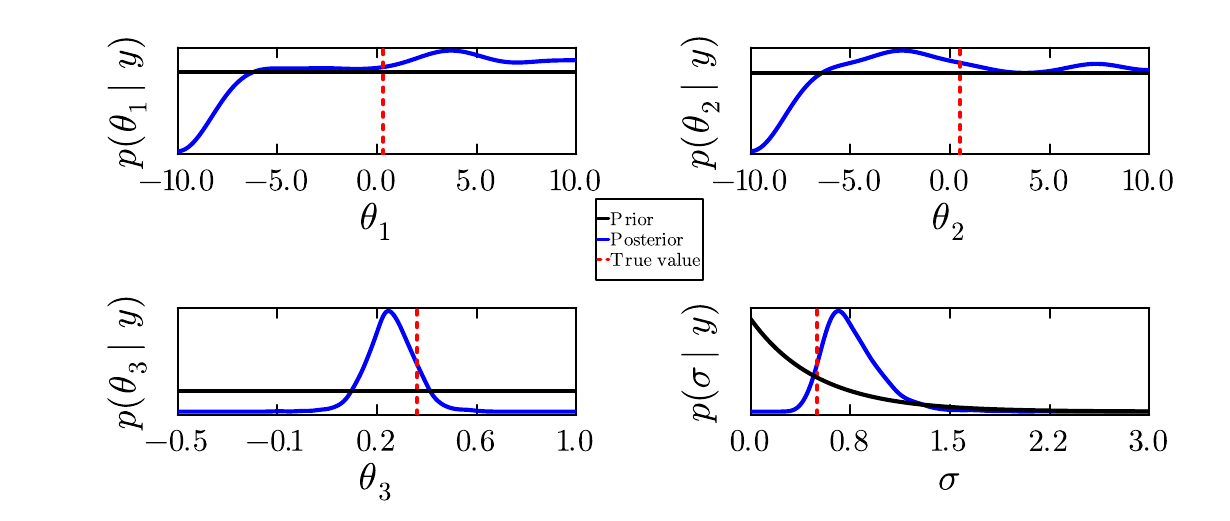}
\caption{Prior and posterior distributions for $\theta_1$, $\theta_2$, $\theta_3$, and $\sigma$ in the linear model. The black and blue curves denote the prior and posterior distributions, respectively, while the red dashed lines indicate the true parameter values.}
\label{Fig:Sloppy_Posterior1}
\end{figure}

\begin{figure}[htp!] 
\centering
\includegraphics[width=0.9\textwidth]{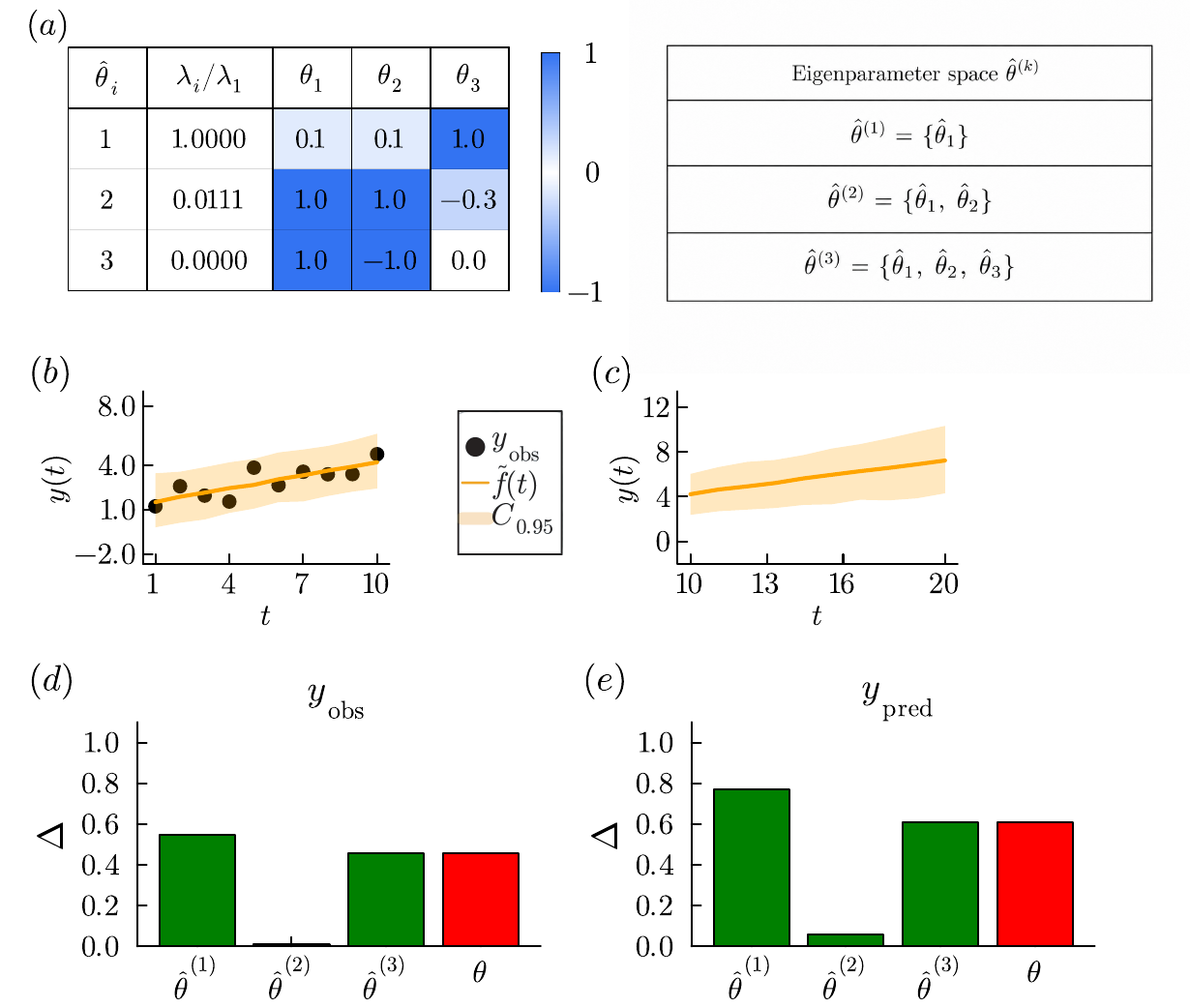}
\caption{Results for the sloppy linear model. (a) Normalised eigenvalues and corresponding normalised eigenvectors obtained from the analysis of model sloppiness, together with the eigenparameter spaces $\hat{\theta}^{(1)}$, $\hat{\theta}^{(2)}$, and $\hat{\theta}^{(3)}$ formed by progressively concatenating the eigenparameters for the information imbalance analysis. (b) and (c) Model outputs for the observation interval and prediction interval, respectively. The black dots denote the observations, the orange line denotes the model output, and the shaded region denotes the 95\% credible interval. (d) and (e) Information imbalance $\Delta$ between the eigenparameter spaces in (a) and the deterministic model outputs generated from the posterior samples over the observation interval and the prediction interval corresponding to (b) and (c), respectively.}
\label{Fig:Sloppy_Result1}
\end{figure}

A structurally non-identifiable linear model with additive Gaussian observation noise is considered. We first define the deterministic model output as
\begin{equation}
f(t;\theta)=\theta_1+\theta_2+\theta_3 t,
\end{equation}
where $\theta = (\theta_1,\theta_2,\theta_3)^\top$. We then consider noisy observations generated from the deterministic model with additive Gaussian noise:
\begin{equation}
\label{eq:linear model noise}
y_i = f(t_i;\theta) + \varepsilon_i,
\qquad
\varepsilon_i \sim \mathcal{N}(0,\sigma^2).
\end{equation}
Ten equally spaced synthetic observations were generated over the interval $t \in [0,10]$ using Eq.~\eqref{eq:linear model noise}, with deterministic parameter values $\theta = (0.3,0.5,0.4)^\top$ and observation noise level $\sigma = 0.5$, as shown by the black dots in Fig.~\ref{Fig:Sloppy_Result1}(b). The posterior distributions of $\theta$ and $\sigma$ were sampled using SMC, with uniform priors $\theta_i \sim \mathcal{U}(-10,10)$ for each component of $\theta$ and an exponential prior $\sigma \sim \mathrm{Exponential}(\mathrm{mean}=0.5)$ for the observation noise parameter as shown in Fig.~\ref{Fig:Sloppy_Posterior1}.  

The analysis of model sloppiness identifies three directions in parameter space, as shown in Fig.~\ref{Fig:Sloppy_Result1}(a). The stiffest direction is mainly dominated by $\theta_3$, the second stiffest direction is mainly dominated by $\theta_1+\theta_2$, and the sloppiest direction is dominated by $\theta_1-\theta_2$. Since the parameters $\theta_1$ and $\theta_2$ appear in the model only through the combination $\theta_1+\theta_2$, they cannot be identified separately, whereas $\theta_3$ is independently identifiable. Consequently, the model has two identifiable degrees of freedom, and we therefore expect two important directions in parameter space. This expected result is well captured by the information imbalance computed for the model outputs over both the observation interval $t \in [0,10]$ and the forecasting interval $t \in [10,20]$, as shown in Fig.~\ref{Fig:Sloppy_Result1}(d) and (e). In both cases, the minimum $\Delta$ is obtained when only the first two directions are included in the $X$ space, identifying these as the two important directions. The subsequent increase in $\Delta$ when the third direction is included indicates that this direction provides no additional information about the model-output neighbourhood structure.

\newpage

\newpage

\subsection{Exponential Decay Model}
\label{sec:Sloppy Case 3} 
A structurally non-identifiable exponential decay model with additive Gaussian observation noise is considered. We first define the deterministic model output as
\begin{equation}
f(t;\theta)
=
\theta_1\theta_2 e^{-\theta_3 t},
\end{equation}
where $\theta = (\theta_1,\theta_2,\theta_3)^\top$. We then consider noisy observations generated from the deterministic model with additive Gaussian noise:
\begin{equation}
\label{eq:exponential decay model noise}
y_i = f(t_i;\theta) + \varepsilon_i,
\qquad
\varepsilon_i \sim \mathcal{N}(0,\sigma^2).
\end{equation}

\begin{figure}[htp!] 
\centering
\includegraphics[width=0.9\textwidth]{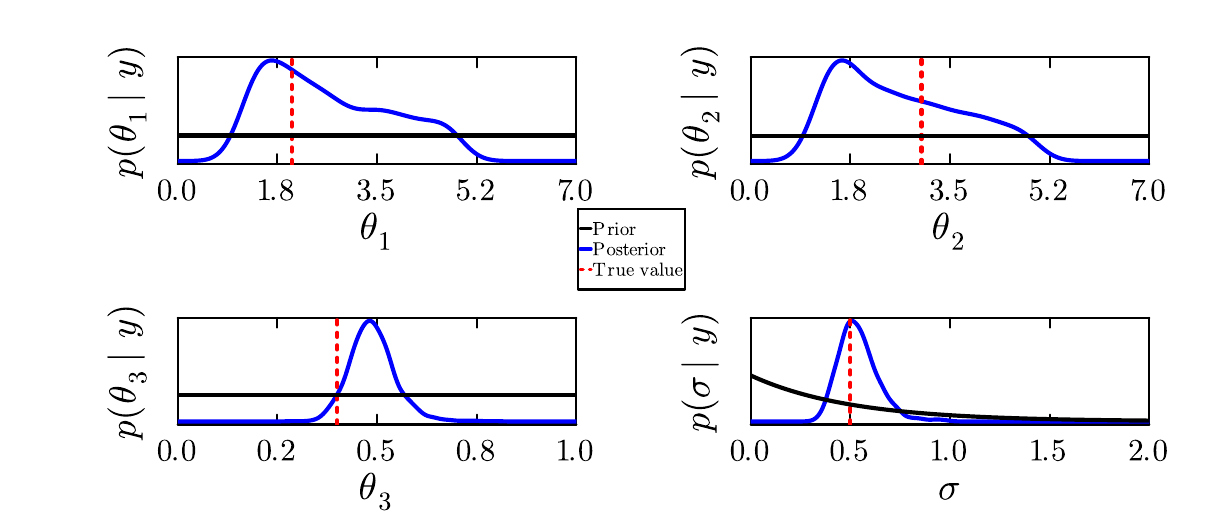}
\caption{Prior and posterior distributions for $\theta_1$, $\theta_2$, $\theta_3$, and $\sigma$ in the exponential decay model. The black and blue curves denote the prior and posterior distributions, respectively, while the red dashed lines indicate the true parameter values.}
\label{Fig:Sloppy_Posterior2}
\end{figure}

\begin{figure}[htp!] 
\centering
\includegraphics[width=0.9\textwidth]{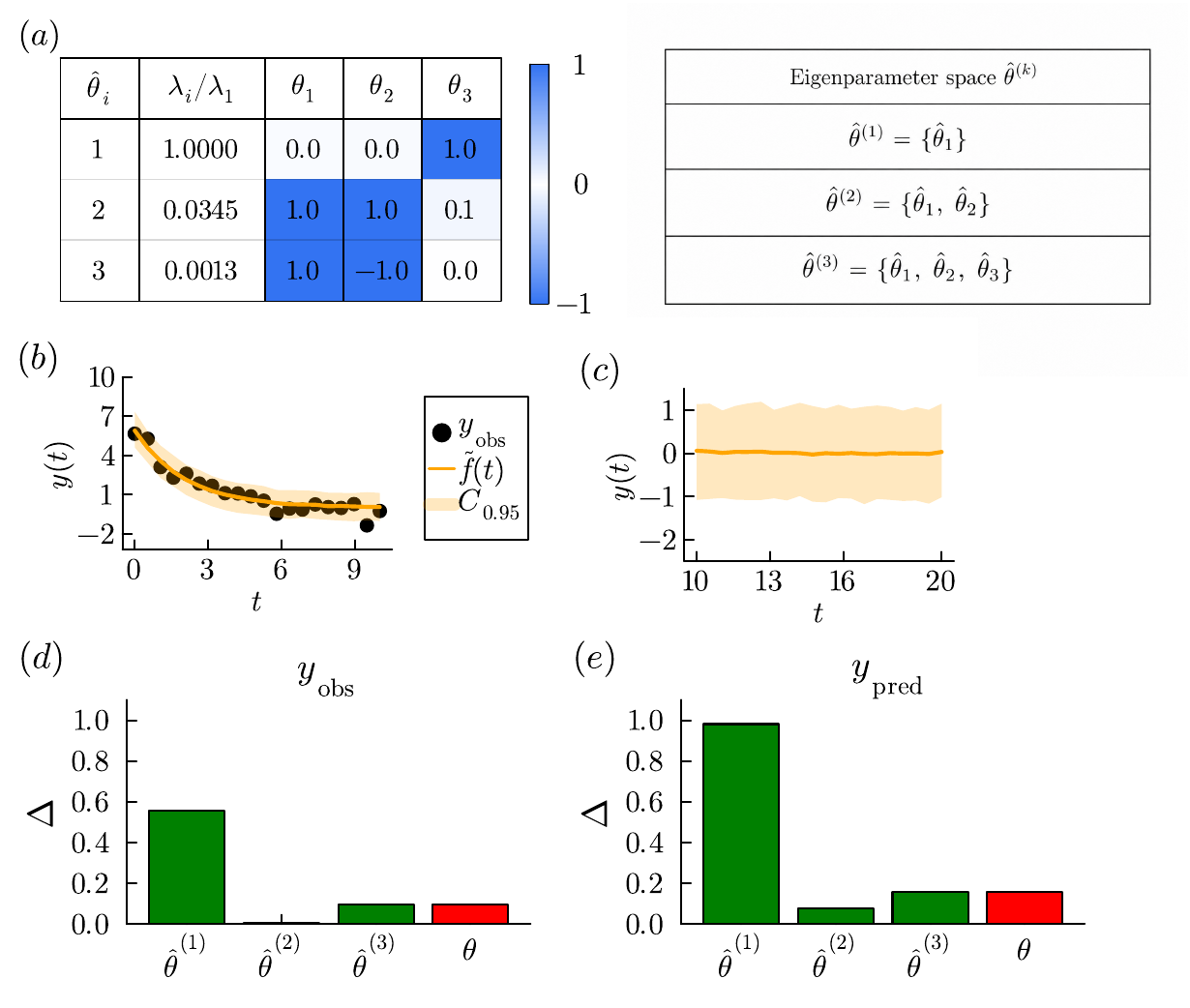}
\caption{Results for the sloppy exponential decay model. (a) Normalised eigenvalues and corresponding normalised eigenvectors obtained from the analysis of model sloppiness, together with the eigenparameter spaces $\hat{\theta}^{(1)}$, $\hat{\theta}^{(2)}$, and $\hat{\theta}^{(3)}$ formed by progressively concatenating the eigenparameters for the information imbalance analysis. (b) and (c) Model outputs for the observation interval and prediction interval, respectively. The black dots denote the observations, the orange line denotes the model output, and the shaded region denotes the 95\% credible interval. (d) and (e) Information imbalance $\Delta$ between the eigenparameter spaces in (a) and the deterministic model outputs generated from the posterior samples over the observation interval and the prediction interval corresponding to (b) and (c), respectively.}
\label{Fig:Sloppy_Result2}
\end{figure}

Ten equally spaced synthetic observations were generated over the interval $t \in [0,10]$ using Eq.~\eqref{eq:exponential decay model noise}, with deterministic parameter values $\theta = (2, 3, 0.4)^\top$ and observation noise level $\sigma = 0.5$, as shown by the black dots in Fig.~\ref{Fig:Sloppy_Result2}(b). The posterior distributions of $\theta$ and $\sigma$ were sampled using SMC, with uniform priors $\theta_i \sim \mathcal{U}(0.01,5)$ for each component of $\theta$, reflecting the assumption based on the model parameterisation that all parameters are strictly positive, and an exponential prior $\sigma \sim \mathrm{Exponential}(\mathrm{mean}=0.5)$ for the observation noise parameter, as shown in Fig.~\ref{Fig:Sloppy_Posterior2}.

Since all model parameters are strictly positive, the posterior samples are log-transformed before performing the analysis of model sloppiness. This is particularly appropriate because $\theta_1$ and $\theta_2$ enter the model through the multiplicative combination $\theta_1\theta_2$, which becomes the linear combination
\begin{equation}
\log(\theta_1\theta_2)=\log(\theta_1)+\log(\theta_2).
\end{equation}
The log transformation therefore allows the identifiable parameter combination to be represented as a linear direction in the transformed parameter space and identified through the analysis of model sloppiness.

The analysis of model sloppiness identifies three directions in parameter space, as shown in Fig.~\ref{Fig:Sloppy_Result2}(a). The stiffest direction is mainly dominated by $\log(\theta_3)$, the second stiffest direction is mainly dominated by $\log(\theta_1)+\log(\theta_2)$, and the sloppiest direction is dominated by $\log(\theta_1)-\log(\theta_2)$. The parameters $\theta_1$ and $\theta_2$ appear in the model only through the product $\theta_1\theta_2$ and therefore cannot be identified separately, whereas $\theta_3$ is independently identifiable. Consequently, the model has two identifiable degrees of freedom, and we therefore expect two important directions in parameter space.

This expected result is well captured by the information imbalance computed for the model outputs over both the observation interval $t \in [0,10]$ and the forecasting interval $t \in [10,20]$, as shown in Fig.~\ref{Fig:Sloppy_Result2}(d) and (e). In both cases, the minimum $\Delta$ is obtained when only the first two directions are included in the $X$ space, identifying these as the two important directions. The subsequent increase in $\Delta$ when the third direction is included indicates that the third direction provides no additional information about the model-output neighbourhood structure. This is consistent with the structural non-identifiability of $\theta_1$ and $\theta_2$, since variations along the direction dominated by $\log(\theta_1)-\log(\theta_2)$ leave the identifiable product $\theta_1\theta_2$ unchanged and therefore do not affect the deterministic model output.

\newpage

\newpage

\section{Constructed conditions for coral calcification predictions}
\label{sec:si-coral-prediction-conditions}

The full 20-parameter and reduced 12-parameter coral calcification models were evaluated under a hypothetical scenario of reduced photosynthetic activity. This scenario was used to examine whether the parameter-space directions identified as important under the observed conditions remain important when gross photosynthesis changes. The prediction conditions were constructed from the 16 experimental conditions reported in Table~1 of \citet{galli2018atp}. The inputs considered here are temperature $T$, seawater total alkalinity $\mathrm{TA}$, seawater dissolved inorganic carbon $\mathrm{DIC}$, gross photosynthesis $P_{\mathrm{g}}$, and dark respiration $R$.

Only gross photosynthesis was modified. Its value was reduced by between $5\%$ and $13\%$ in the eight light conditions. The resulting inputs are listed in Table~\ref{tab:si-coral-prediction-conditions}. Gross photosynthesis remained zero in the eight dark conditions. Temperature, total alkalinity, dissolved inorganic carbon, and dark respiration retained their original values in every condition. The prediction dataset therefore contains eight modified light conditions and eight unchanged dark conditions.

\begin{table}[htbp]
\centering
\small
\setlength{\tabcolsep}{5pt}
\caption{Prediction conditions and original calcification observations stored in \texttt{dataset\_forecast.mat}. Rows a--p correspond to the conditions in Table~1 of \citet{galli2018atp}. Here, $T$ is temperature, $\mathrm{TA}$ is seawater total alkalinity, $\mathrm{DIC}$ is seawater dissolved inorganic carbon, $P_{\mathrm{g}}$ is gross photosynthesis, $R$ is dark respiration, and $G_{\mathrm{obs}}$ is the original observed calcification rate. Units are $^{\circ}\mathrm{C}$ for $T$, $\mu\mathrm{mol}\,\mathrm{kg}^{-1}$ for $\mathrm{TA}$ and $\mathrm{DIC}$, and $\mathrm{nmol}\,\mathrm{cm}^{-2}\,\mathrm{h}^{-1}$ for $P_{\mathrm{g}}$, $R$, and $G_{\mathrm{obs}}$. Negative respiration values follow the source-data convention for oxygen consumption. The values of $G_{\mathrm{obs}}$ were measured under the original conditions and are retained for reference; they are not observations under the modified photosynthesis rates.}
\label{tab:si-coral-prediction-conditions}
\medskip
\begin{tabular}{crrrrrr}
\hline
Condition & $T$ & $\mathrm{TA}$ & $\mathrm{DIC}$ & $P_{\mathrm{g}}$ & $R$ & $G_{\mathrm{obs}}$ \\
\hline
a & 21.7 & 2538 & 2201 & 0 & -606.618 & 102.7 \\
b & 21.7 & 2538 & 2201 & 1339.412360 & -606.618 & 247.8 \\
c & 13.4 & 2540 & 2262 & 0 & -121.324 & 36.4 \\
d & 13.4 & 2540 & 2262 & 145.588608 & -121.324 & 80.2 \\
e & 24.5 & 2541 & 2203 & 0 & -816.176 & 143.3 \\
f & 24.5 & 2541 & 2203 & 1477.389650 & -816.176 & 266.8 \\
g & 16.4 & 2540 & 2254 & 0 & -595.588 & 45.2 \\
h & 16.4 & 2540 & 2254 & 1002.573000 & -595.588 & 101.2 \\
i & 21.7 & 2543 & 2317 & 0 & -452.206 & 99.7 \\
j & 21.7 & 2543 & 2317 & 1276.216920 & -452.206 & 232.0 \\
k & 13.4 & 2538 & 2378 & 0 & -121.324 & 35.0 \\
l & 13.4 & 2538 & 2378 & 317.978160 & -121.324 & 71.8 \\
m & 24.5 & 2546 & 2315 & 0 & -716.912 & 106.3 \\
n & 24.5 & 2546 & 2315 & 1541.143580 & -716.912 & 241.0 \\
o & 16.4 & 2545 & 2374 & 0 & -419.118 & 42.4 \\
p & 16.4 & 2545 & 2374 & 653.161820 & -419.118 & 108.4 \\
\hline
\end{tabular}
\end{table}

The file \texttt{dataset\_forecast.mat} stores these conditions in a $16\times6$ array, with rows corresponding to conditions a--p. Columns 1--5 contain $T$, $\mathrm{TA}$, $\mathrm{DIC}$, $P_{\mathrm{g}}$, and $R$, respectively. Column 6 retains the observed calcification rates from the original experimental conditions, in $\mathrm{nmol}\,\mathrm{cm}^{-2}\,\mathrm{h}^{-1}$. These measurements refer to the original conditions and do not provide observations of the response to the modified photosynthesis rates.

For each model, the posterior parameter samples obtained by \citet{vollert2023strategic} were used to calculate noise-free steady-state calcification rates under all 16 prediction conditions, without recalibrating the model. The 16 rates obtained from each posterior sample formed the model-output vector used in the information-imbalance analysis. The posterior samples and the directions identified through the analysis of model sloppiness were kept fixed between the original and modified conditions.

\newpage
% Load references.bib from the existing Supplementary Material folder.
% In the project-root latexmkrc, add:
% $ENV{'BIBINPUTS'} = './Supplementary_Material//:' . ($ENV{'BIBINPUTS'} // '');
\bibliographystyle{plainnat}
\bibliography{Supplementary_Material/references}